\documentclass[11pt,a4paper]{article}
\usepackage{jheppub} 
\usepackage{multirow}
\usepackage[capitalize,noabbrev]{cleveref}
\newcommand{\mar}[1]{\textcolor{orange}{#1}}
\newcommand{\marcanc}[1]{\begingroup\let\oldcref\cref\def\cref##1{\mbox{\oldcref{##1}}}\color{orange}\sout{#1}\endgroup}
\usepackage{amsmath, bbold}
\usepackage{slashed}
\usepackage{appendix}
\usepackage[dvipsnames]{xcolor}
\usepackage[normalem]{ulem}
\usepackage{graphicx, float}
\usepackage{tikz}
\usetikzlibrary{decorations.pathmorphing, positioning, calc, arrows.meta, math}
\usepackage{pgfplots}
\usepgfplotslibrary{fillbetween}
\pgfplotsset{compat=1.18, set layers}
\graphicspath{{./figures/}}
\usepackage{booktabs}

\usepackage[capitalize]{cleveref}

\crefname{equation}{Eq.}{Eqs.}
\Crefname{equation}{Eq.}{Eqs.}

\usetikzlibrary{decorations.markings}

\tikzset{
  FD fermion/.style={line width=.35pt},
  FD Higgs/.style={
    line width=.4pt,
    dashed,
    dash pattern=on 2.2pt off 1.7pt,
    postaction={decorate},
    decoration={
      markings,
      mark=at position .5 with
        {\arrow{Stealth[length=3.8pt,width=3.5pt]}}
    }
  }
}

\newcommand{\FDHiggsPanel}[1]{%
  \coordinate (P) at (0, .35);
  \coordinate (M) at (0,-.35);
  \coordinate (B) at (-1.10, 1.45);
  \coordinate (U) at ( 1.10, 1.45);
  \coordinate (T) at (-1.10,-1.45);
  \coordinate (E) at ( 1.10,-1.45);

  \draw[FD fermion] (-2.15, 2.50) -- (P) -- (2.15, 2.50);
  \draw[FD fermion] (-2.15,-2.50) -- (M) -- (2.15,-2.50);
  \node[above left]  at (-2.15, 2.50) {$u_L$};
  \node[above right] at ( 2.15, 2.50) {$d_{Lj}$};
  \node[below left]  at (-2.15,-2.50) {$d_{Lk}$};
  \node[below right] at ( 2.15,-2.50) {$\nu_{\tau L}$};

  \ifnum#1=1\relax
    \draw[FD Higgs] (U) -- node[above=4pt] {$H^\pm$} (B);
    \draw[FD Higgs] (T) -- node[below=4pt] {$H^\pm$} (E);
    \node at (0,-3) {\textbf{(a)}};
  \else
    \draw[FD Higgs] (T) -- node[left=4pt]  {$H^\pm$} (B);
    \draw[FD Higgs] (U) -- node[right=4pt] {$H^\pm$} (E);
    \node at (0,-3) {\textbf{(b)}};
  \fi

  \foreach \vertex in {B,U,T,E}
    \fill (\vertex) circle (1.05pt);

  \node at (-.42, 1.08) {$b_R$};
  \node at ( .35, 1.08) {$t_R$};
  \node at (-.35,-1.08) {$t_R$};
  \node at ( .42,-1.08) {$\tau_R$};
  \node[left]  at (-1.30, 1.20) {$y_b V_{ub}^{*}$};
  \node[right] at ( 1.30, 1.20) {$y_t V_{tj}$};
  \node[left]  at (-1.30,-1.20) {$y_t V_{tk}$};
  \node[right] at ( 1.30,-1.20) {$y_\tau$};
  \node at (0,0) {$Q^{duue}_{3333}$};
}

\newcommand{\U}[1]{\mathrm{U}(#1)}

\definecolor{darkred}{rgb}{0.6,0,0}
\definecolor{darkpurple}{rgb}{0.5,0,0.5}

\def\z2{$\mathbb{Z}_2$}
\def\z3{$\mathbb{Z}_3$}
\def\321{$SU(3)_c \times S\U{2}_L \times \U{1}_\mathrm{Y}$}

\def\555{\ensuremath{SU(5)^3}}

\def\24{\ensuremath{\mathbf{24}}}

 \usepackage{parskip} 

\newcommand{\commentout}[1]{} 

\author{Joe Davighi}
\author{and Marko Pesut}

\affiliation{DAMTP, University of Cambridge, Wilberforce Road, Cambridge CB3 0WA}
\emailAdd{jed60@cam.ac.uk}
\emailAdd{mp2296@cam.ac.uk}

\title{Instanton-induced proton decay in flavour deconstruction models
}

\abstract{Flavour deconstruction seeks to explain the hierarchies in fermion masses and mixings by splitting the Standard Model gauge symmetry into different factors acting on the different families. This gauge structure immediately leads to enhanced instanton effects, because only one generation of fermions is needed to soak up the zero modes mandated by an instanton. This generates $\Delta B = 1$ processes absent in the Standard Model, even though all the renormalisable interactions of the model preserve baryon number.
We systematically calculate the instanton-induced proton decay signatures in multi-scale deconstruction models addressing the flavour puzzle.
The leading channels are $p \to K^+ \bar\nu$, which probes the low-scale breaking step (mixing the light generations with the third), and $p \to e^+ \pi^0$, which probes the high-scale breaking step (splitting the first two generations). 
We find the constraints are strong, especially for deconstructed ${\rm SU}(2)_L$. The bounds are strikingly insensitive to mass scale and flavour suppressions, being dominated by the exponential dependence on the gauge coupling. Proton decay rules out otherwise-allowed regions of parameter space with a large coupling to the third generation, even for gauge boson masses exceeding 100 TeV.
}

\begin{document}
\setlength{\oddsidemargin}{\dimexpr(\paperwidth-\textwidth)/2-1in-\hoffset\relax}
\setlength{\evensidemargin}{\oddsidemargin}
\maketitle
\flushbottom
\section{Introduction}

Instantons are central to the non-perturbative structure of 4-d gauge theories. 
An instanton is a gauge field configuration that is characterised, in Euclidean signature, by the quantised flux integral 
\begin{equation} \label{eq:c2}
    c_2=\int_{M_4} \frac{\mathrm{Tr} (f \wedge f)}{8\pi^2}
\end{equation} 
being a non-zero integer, while the action is finite~\cite{Belavin:1975fg}.\footnote{ Whether the second Chern number $c_2$ can be non-zero at all depends on the topology of the spacetime manifold $M_4$. For non-abelian gauge fields, as we are interested in here, the integral can be non-zero on $S^4$. } This means the field configuration is topologically non-trivial, but nevertheless pure gauge, at infinity. The instantons are moreover solutions to the Euclidean equations of motion, and so the saddle-point approximation to the Euclidean path integral receives relevant contributions from each instanton sector. These contributions are weighted by the phase $e^{i\vartheta c_2}$, where $\vartheta$ is a free parameter known as a `theta angle'.
In QCD, summing over the instanton saddle points makes the $\vartheta$ angle physical, and determines the vacuum structure of the theory. 

To unpack the physical implications of instantons, the Atiyah--Singer index theorem~\cite{atiyah1963index} plays a key role. 
For a massless Dirac fermion in $\mathbf{r}$ of the gauge group,
the index theorem relates the number of left- and right-handed zero modes, $n_{L,R}$, to the instanton flux:
\begin{equation} \label{eq:AS}
    n_L - n_R = \frac{1}{8\pi^2} \int_{M_4} \mathrm{Tr}_{\mathbf{r}} (f \wedge f) = 2 T(\mathbf{r}) c_2, 
\end{equation}
where $T(\mathbf{r})$ is the Dynkin index of the representation.
Thus, for non-zero instanton number, the fermion field is compelled to have chiral zero modes.
This restricts which correlation functions could be sensitive to instanton configurations. If we perform the path integral only over the fermion field, and we suppose any interactions (beyond the canonical gauge coupling) are weak,\footnote{The conclusion will nevertheless persist away from weak coupling, given we are concerned here with a quantised (topological) effect. }
then we pick up the functional determinant of the Euclidean Dirac operator $\mathcal{D}=i\slashed{D}= i\gamma^\mu( \partial_\mu +a_\mu)$~\cite{Witten:2015aba},
\begin{equation}
    Z_\psi[a] = \int D \psi D \bar{\psi} e^{i\int d^4 x\,  \bar{\psi} \mathcal{D} \psi} + \dots \,\,\,\,
    \sim \prod_{\lambda_i\, \in \, \mathrm{Spec}( \mathcal{D})} \lambda_i \,\, , 
\end{equation}
that is, the product of its eigenvalues, suitably regulated. If there are zero modes, as there must be in an instanton background by~\eqref{eq:AS}, then that product is zero.
Thus, if we are to obtain a non-zero contribution to a correlation function $\langle \mathcal{O} \sim (\bar{\psi} {\psi})^n \rangle$ from an instanton configuration, then the insertion of the operator $\mathcal{O}$ must cancel these zero modes. 
For example, inserting $\mathcal{O}=\bar{\psi}\psi$ allows one to saturate the two Grassmann integration variables associated with a single Dirac zero mode.
In our general setup, we need an operator to have $N=2T(\mathbf{r}) |c_2|$ fermion insertions to obtain a non-zero contribution from the $c_2$-instanton sector to our partition function.\footnote{Note that if we are considering Dirac fermions, like for QCD, $N$ is technically counting the number of fermion bilinear insertions; while for Weyls, $N$ counts the number of $\psi$ insertions.}

In this way, the index theorem gives us sharp selection rules that govern when instantons can matter. While our discussion has so far been in Euclidean signature, these selection rules carry over to constrain $S$-matrix elements in Minkowski signature after analytic continuation, as appreciated by 't Hooft~\cite{tHooft:1976rip,tHooft:1976snw}. 
The corresponding interactions are often known as {\em 't Hooft vertices} accordingly.
The selection rules depend crucially on the spectrum of fermion fields (chiral or vector-like) that couple to the gauge field.

\subsubsection*{Instantons in the Standard Model}
Let us consider the electroweak sector of the Standard Model (SM). Here, the phenomenological importance of instantons is less cut and dried than for QCD, given electroweak symmetry is not linearly realised in the deep infrared, but only above $\mathcal{O}(100)$ GeV. Rather than considering vacuum effects, one should ask whether instantons can contribute to the electroweak $S$-matrix. 
Because there are three generations of fermions, the ${\rm SU}(2)_L$ instantons in the SM could only contribute to correlation functions with insertions from all three generations of quark and lepton doublets. The 't Hooft vertices are
\begin{equation}
    C_{\text{SM}}^{\text{'tH}}\mathcal{O}_{\mathrm{SM}}^{\text{'tH}} \sim \frac{e^{-8\pi^2/g^2_v}}{v^{14}}\prod_{i=1}^3 \epsilon^{abc} q_{L,i}^a q_{L,i}^b q_{L,i}^c \ell_{L,i}\, ,
\end{equation}
where we include the leading dependence on the gauge coupling $g_v$, where the subscript indicates the scale at which the running coupling should be evaluated, and on the scale (here $v$). 
This operator has 12 external fermions, 
with mass-dimension 18. We thus expect a huge dimensionful suppression.\footnote{At high temperatures, the corresponding $\Delta B = \Delta L = 3$ process is expected to proceed via the sphaleron process~\cite{Manton:1983nd,Klinkhamer:1984di}, which describes a real-time transition over the energy barrier. } 

We also notice that such 't Hooft vertices violate baryon number symmetry, while preserving $B-L$. This is not a coincidence: there is a mixed ABJ-type anomaly between ${\rm U}(1)_B$ and ${\rm SU}(2)_L$, which gives an anomalous current algebra relation of the form $d \star  j_B \sim \frac{1}{8\pi^2} \mathrm{Tr}_{\mathbf{r}} (f_L \wedge f_L)+\dots$ If we insert the operator $\mathcal{O}_{\mathrm{SM}}^{\text{'tH}}$ inside a correlation function of $\partial_\mu j^\mu_B$, the instanton configurations activate the right-hand-side of this anomalous Ward identity meaning the 't Hooft vertices will generically violate the $B$ current. The fact that there are three generations of matter required to cancel zero modes in the instanton background means that such violations can occur only in units of three in the SM:
\begin{equation}
    \mathcal{O}_{\mathrm{SM}}^{\text{'tH}} \implies \Delta B = 3 \quad \text{(SM)}\, .
\end{equation}
Thus, perhaps fortuitously, these instanton effects do not pose a problem for nucleon decay within the Standard Model.

It is very likely, however, that the SM is not the end of the story, certainly in the electroweak sector. The SM is afflicted by many structural problems and puzzles, such as the origin of the electroweak scale and the reason for its stability, or the unexplained hierarchical pattern of fermion masses and quark mixing angles.
When we go beyond the Standard Model (BSM) to address such issues, models may invoke extra matter fields coupled to ${\rm SU}(2)_L$. For example, vector-like fermions (VLFs) might be invoked in a Froggatt--Nielsen-like solution to the flavour puzzle~\cite{Froggatt:1978nt}; another example is provided by the `minimal dark matter' paradigm~\cite{Cirelli:2005uq}. If the extra fermions are not so heavy, this would only exacerbate the irrelevance of the 't Hooft vertices compared to the SM case. 

\subsubsection*{Instantons from flavour deconstruction}

There are, however, model-building frameworks in which {\em fewer} fermion multiplets couple to gauge fields.
One is the idea of flavour deconstruction, which postulates separate copies of the electroweak gauge fields acting on the different generations. 
In particular, a gauge symmetry of the form $G^{[12]}\times G^{[3]}$, where $G^{[12]}$ acts only on the first two generations and $G^{[3]}$ only on the third, could be linearly realised close to the TeV scale, 
explaining the hierarchy between light fermion masses and those of the third generation, and the smallness of quark mixing~\cite{Bordone:2017bld,Davighi:2023iks}.
Because such models feature non-abelian electroweak symmetries coupled to only one (or two) fermion generation, one expects 't Hooft vertices with far fewer fermion legs than in the SM. 

To illustrate this, consider a model with a gauge factor $ {\rm SU}(2)_R^{[3]}$ active at $\Lambda \sim$ TeV~\cite{Davighi:2022bqf,Covone:2024elw,Davighi:2025cqx}. 
We expect instanton contributions to operators with only 4 fermions, all third-generation:
\begin{equation} \label{eq:inst_dec_intro}
    C_{[3]}(\Lambda) \mathcal{O}_R^{[3]} \sim \frac{e^{-8\pi^2/g^2_\Lambda}}{\Lambda^2} \epsilon^{abc} q_{R,3}^a q_{R,3}^b q_{R,3}^c \ell_{R,3} \qquad \implies \qquad \Delta B_3 = 1 \quad \text{(Deconstruction)}
\end{equation}
where this time the relevant gauge coupling is evaluated at the matching scale $\Lambda$.
The same ABJ anomaly structure mentioned above means such vertices violate baryon number, however the direct violation occurs within the third generation. Crucially, baryon number violation can now occur by a single unit. Recovering the SM at low energies does not restore the SM selection rule for instantons; rather, the $\Delta B=1$ operators generated at the deconstruction stage survive down to low energy. 
Furthermore, the relevant gauge coupling can be significantly enhanced compared to the SM value. The breaking pattern fixes $\frac{1}{g_{12}^2}+\frac{1}{g_3^2}=\frac{1}{g^2}$  $\implies g_3 \geq g$, and indeed $g_3 \gg g$ can be favoured phenomenologically. 
Due to the exponential dependence on the gauge coupling~\eqref{eq:inst_dec_intro}, this can hugely enhance the instanton amplitudes, dominating over the power-law suppression with scale $\Lambda$.


The strongest experimental bounds on baryon number violation come, of course, from the first generation not the third.
Because there is quark flavour violation encoded in the Cabibbo--Kobayashi--Maskawa (CKM) matrix, quantum loop effects will translate this into a violation of first generation baryon number. This occurs at least by 2-loop order,\footnote{Nucleon decay induced by heavy-flavour baryon-number violation was studied at the operator level in Ref.~\cite{Hou:2005iu}, which estimated the contribution of a $ttb\tau$ interaction to $n\to\pi^0\bar\nu_\tau$, while more recent indirect limits from nucleon decay have been derived on operators containing bottom and top quarks~\cite{Beneke:2024hox,Gisbert:2024sjw}. In particular, Ref.~\cite{Beneito:2025fzf} studied the contribution of the purely third-generation operator $Q_{duue}^{3333}$ to $p\to K^+\bar\nu$ through iterated one-loop running, while renormalisation group (RG) running for the baryon-number-violating part of the Standard Model effective field theory (SMEFT) was studied comprehensively at one~\cite{Alonso2014BNVRGE} and two loops~\cite{Banik2026BNVRGE}.}
\begin{equation}
    \Delta B_3 = 1 \quad \xrightarrow{\text{CKM, 2-loop RGE}} \quad 
    \text{proton decay~} \textit{e.g.} \,\, p \to K^+ \bar{\nu}
\end{equation}
Even with suppression by CKM factors, two-loop factors, and $v^2/M^2$, we find this is a sizeable effect for flavour deconstruction near the TeV scale, and even for far higher scales.

Many aspects of this story have already been appreciated in the literature.
Ref.~\cite{Buchalla:1995dp} already noted that a strong
$\mathrm{SU}(2)_L$ or $\mathrm{SU}(2)_R$ interaction acting on the third generation could produce sizeable instanton-induced $B+L$ violation. 
Family-non-universal ${\rm SU}(2)^{[12]}\times {\rm SU}(2)^{[3]}$ was then studied in~\cite{Morrissey:2005uza}, including an estimate of the $p\to K^+\bar\nu_\tau$ decay, and of dinucleon decays coming from the ${\rm SU}(2)_L^{[12]}$ -- two signatures that we revisit in this work. Ref.~\cite{Fuentes-Martin:2014fxa} subsequently incorporated inter-family mixing into the instanton zero modes, for the case of deconstructed ${\rm SU}(2)_L$ only, and analysed the resulting proton and tau decays. 

\subsubsection*{Summary of this work}

This is a phenomenological paper, whose primary purpose is to systematically explore the instanton effects in flavour deconstruction models, and to derive the constraints coming from the most relevant $\Delta B = 1$ decays for each model. 
We consider model setups that address the SM flavour problem, generating the Yukawa hierarchies via a multi-scale breaking pattern (summarised pictorially in Fig.~\ref{fig:symmetry-breaking}). There are two key steps:
\begin{itemize}
    \item {$\mathbf {\Lambda_3 \sim}$ \textbf{TeV}}: linking of $G^{[12]} \times G^{[3]} \to G$ as described, which generates the mass hierarchy between the third generation and the two lighter generations, as well as the smallness of CKM mixing with the third generation.
    \item {$\mathbf {\Lambda_{12} \gtrsim 500}$ \textbf{TeV}}: linking of $G^{[1]} \times G^{[2]} \to G^{[12]}$, which generates the mass hierarchy between the two light generations and the Cabibbo angle.
\end{itemize} 
Given this setup, our analysis separates into a deconstruction of left- and right-handed ${\rm SU}(2)$ gauge symmetries.
For each, 
we compute the $\Delta B = 1$ decays, starting from the instanton-generated 't Hooft vertices and then running down to the relevant nucleon scale, using two-loop RGEs where necessary.
We compare the predictions for different
quark alignment scenarios, and for both light and heavy right-handed neutrinos.
We also determine how further reunifying the two light families into an
$\mathrm{Sp}(4)$ fundamental, as proposed in Ref.~\cite{Davighi:2022bqf}, changes the instanton vertex and the
resulting nucleon-decay constraints.

We find the constraints are strong, being competitive with (and very complementary to) the otherwise leading constraints on these models, which come from electroweak precision tests and high-$p_T$ Drell--Yan measurements~\cite{deBlas:2025gyz}.
This is especially the case for deconstructing ${\rm SU}(2)_L$, where the parameter space is already being squeezed by the combination of constraints. This difference, compared to hypercharge, is due in part simply to the larger $g_L$ gauge coupling.\footnote{It is also worth noting that there are compelling flavour models that deconstruct hypercharge (or related ${\rm U}(1)$ symmetries) without invoking any ${\rm SU}(2)_R$ unification~\cite{Davighi:2023evx,Barbieri:2023qpf,FernandezNavarro:2023rhv,Davighi:2025cqx}, which avoid these instanton constraints entirely.}
To give an idea, the contributions to $p \to K^+ \bar\nu$ induced from the ${\rm SU}(2)_{L,R}^{[3]}$ instantons give a constraint
\begin{equation}
    g_L^{[3]} \lesssim 1.3, \quad 
    g_R^{[3]} \lesssim 1.5, \qquad \text{for}\,\, \Lambda_3 = 10 \,\,\text{TeV .}
\end{equation}
The $\Lambda_{12}$ breaking step contributes to $p \to e^+ \pi^0$, which squeezes the gauge mixing angle $\arctan(g_{12}/g_3)$ from the opposite direction -- although this depends on more model-building assumptions.
Our main results are summarised in Figs.~\ref{fig:pheno_lowscale} and \ref{fig:pheno_highscale}.


One very distinctive feature is that the exponential dependence on the gauge coupling makes these bounds largely insensitive to the particularities of the flavour suppression. We consider scenarios  that differ by almost four orders of magnitude in their flavour and loop suppression, yet yield very similar bounds on the corresponding gauge couplings in the end; the non-perturbative dependence of the instanton action means a small shift in $g$ can soak up an otherwise huge suppression/enhancement factor.



The rest of the paper is structured as follows. In \S \ref{sec:dec} we briefly review the flavour deconstruction hypothesis in relation to the SM flavour puzzle.
In \S \ref{sec:inst} we set out our formalism for performing semi-classical instanton calculations needed to estimate the 't Hooft vertices generated in flavour deconstruction models, and we detail the leading RG running effects that are crucial for phenomenology.
In \S \ref{subsec:pheno} we turn to phenomenology. 
We connect the baryon-number-violating operators to the nucleon decay observables that give the most stringent bounds, and we compute those bounds for a survey of flavour deconstruction models that could explain the flavour puzzle. We divide our analysis into contributions from low- and high-scale flavour non-universal dynamics, and in \S \ref{sec:discussion} we discuss the results and put them in the context of the other leading bounds from $B$-conserving observables. We summarise and conclude in \S \ref{sec:conc}.

{\textit{Note added:}
One compelling ultraviolet (UV) motivation for deconstructing electroweak symmetry is that this can emerge from a theory of electroweak flavour unification~\cite{Davighi:2022fer,Kuo:1984md,Davighi:2022vpl,Gosnay:2026dye} deep in the UV, in which we embed gauged $\prod_{i=1}^3 {\rm SU}(2)_X^{[i]} \hookrightarrow {\rm Sp}(6)_X$ for $X=L$ or $R$. The instanton-induced constraints from proton decay in that model, assuming a one-scale symmetry breaking step, were recently presented in Ref.~\cite{Koren:2026sbx} while the present work was being finalised. 
We compare with their findings briefly in \S \ref{sec:discussion}.}

\section{Flavour deconstruction near the TeV} \label{sec:dec}

The Yukawa interactions of the Standard Model exhibit a particular structure that is well-described by invoking approximate global symmetries. For instance, the up-type Yukawa matrix has approximate ${\rm SU}(2)_q \times {\rm SU}(2)_u$ flavour symmetry, with the leading breaking being due to the charm Yukawa and the $V_{cb}$ mixing angle -- both per-cent level effects. This can be encoded via the spurions~\cite{Barbieri:2011ci,Isidori:2012ts,Fuentes-Martin:2019mun} 
\begin{equation} \label{eq:yuk}
    Y_u \sim y_t
    \begin{pmatrix}
        \Delta_u & V_u \\
        0 & 1
    \end{pmatrix}, \qquad 
    \Delta_u \approx \begin{pmatrix}
        0&0\\0&y_c/y_t
    \end{pmatrix}, \quad V_u \approx \begin{pmatrix}
        0 \\ \epsilon_f V_{cb}
    \end{pmatrix}
\end{equation}
where $\Delta_u$ is a bi-doublet of ${\rm SU}(2)_q \times {\rm SU}(2)_u$ and $V_u$ is a doublet of ${\rm SU}(2)_q$ only; the parameter $\epsilon_f$ encodes the degree of up-alignment regarding the generation of the $V_{cb}$ angle.

Furthermore, any new physics contributions to flavour-changing processes that break these approximate ${\rm SU}(2)^3 := {\rm SU}(2)_q \times {\rm SU}(2)_u \times {\rm SU}(2)_d$ quark flavour symmetries -- such as kaon mixing or $D$-meson mixing -- are very tightly constrained. This means that, if there is BSM physics close to the TeV scale, it must also respect at least part of this flavour symmetry acting on the light generations, with ${\rm SU}(2)_q$ being more-or-less essential~\cite{Greljo:2025mwj}.
The further mass splitting {\em between} the light generations, and the Cabibbo mixing, are explicit ${\rm SU}(2)^3$ flavour breaking effects. These refine the texture in~\eqref{eq:yuk}, and can naturally come from dynamics at a higher scale $\Lambda_{12}$; indeed, the precision flavour constraints require this to be so, with $\Lambda_{12} \gtrsim 100$ TeV or so. 

This kind of flavour structure, which we emphasize is required in both the SM and BSM couplings, could arise accidentally as a result of flavour non-universal gauge interactions. 
Flavour deconstruction, an idea which goes back to Ref.~\cite{Li:1981nk}, is one way to achieve this. The idea is to split part of the SM's flavour-universal ${\rm SU}(3)_c \times {\rm SU}(2)_L \times {\rm U}(1)_Y$ gauge symmetry into separate factors acting on different generations. 
At the TeV scale, the gauge structure should enshrine the approximate ${\rm SU}(2)$ flavour symmetries just described, so the viable low-scale embeddings all take the form~\cite{Davighi:2023iks}
\begin{equation} \label{eq:G3}
    G_{\rm{TeV}} = H^{[12]} \times H^{[3]} \times H_U
\end{equation}
where $H^{[12]}$ acts on the two light generations, $H^{[3]}$ on the third generation and the Higgs, and in general there may be some factor $H_U$ that acts universally. 

Different choices of $G_{\rm{TeV}}$ in this class produce different Yukawa textures.
For this discussion, it is helpful to decompose hypercharge into its vector-like part, which acts as $B-L$ on all fermions, and a ${\rm U}(1)_R$ symmetry that acts on all right-handed fields and the Higgs. The charges of the SM fields are recorded in Table~\ref{tab:gauge}. 
For example, if we deconstruct any pair of ${\rm SU}(2)_L$, ${\rm U}(1)_R$, or ${\rm U}(1)_{B-L}$, then $G_{\rm TeV}$ permits only the $Y_{33}^{u,d,e}$ Yukawa interactions at the renormalisable level~\cite{Davighi:2023iks}. Common to all models is that the other Yukawa interactions would then be generated after the spontaneous breaking of $G_{\rm TeV}$ down to the SM, and that this requires some additional layer of new particles above the TeV, such as vector-like fermions or extra scalars coupled to the light generations. The extra states will, in our setup, have masses larger than the typical inverse instanton size (see \S \ref{sec:inst}), meaning their effects can be treated via effective interactions obtained by integrating them out.

\begin{table}
\begin{center}
\begin{tabular}{|c|c||c|ccc|}
\hline
Field(s) & Chirality & ${\rm SU}(3)$ & ${\rm SU}(2)_L$ & ${\rm U}(1)_{B-L}$ & ${\rm U}(1)_R \subset {\rm SU}(2)_R$ \\
\hline
$H$ & - & ${\bf 1}$ & ${\bf 2}$ & $0$ & $-3$ \\
$\psi_L$ & L & ${\bf 3}$ or ${\bf 1}$ & ${\bf 2}$ & $1$ or $-3$ & $0$\\
$\psi_R$ & R & ${\bf 3}$ or ${\bf 1}$ & ${\bf 1}$ & $1$ or $-3$ & $\pm 3$\\
\hline
\end{tabular}
\end{center}
\caption{Representations of SM fields under ${\rm SU}(3)_c \times {\rm SU}(2)_L \times {\rm U}(1)_{B-L} \times {\rm U}(1)_R$.
} \label{tab:gauge}
\end{table}

The breaking of $G_{\rm TeV} \xrightarrow{\Lambda_3} G_{\text{SM}}$ produces gauge bosons coupled differently to the third generation {\em vs.} the light generations. 
Because this breaking pattern respects approximate ${\rm SU}(2)$ flavour symmetries acting on the light generations, flavour bounds permit this breaking to occur close to the TeV. 
Moreover, once we consider its effect on the Higgs sector, arguably such dynamics {\em should} be close to the TeV scale, if present~\cite{Davighi:2023iks,Davighi:2025icd}:
the direct coupling of the heavy gauge bosons to the Higgs induces corrections to the Higgs mass squared at one loop\footnote{If only colour, or $B-L$ symmetry, is deconstructed, then the Higgs mass correction is pushed back to two loops~\cite{Davighi:2023iks}.}
that scale quadratically with $\Lambda_3$. Thus, in the absence of some mechanism for stabilising the weak scale, this dynamics ought to occur close to the TeV to not dramatically worsen the little hierarchy problem.

\begin{figure}[tbp]
    \centering
    \begin{tikzpicture}[
        x=1.05cm, y=1cm,
        line cap=round,
        levelsp/.style={draw=magenta!80!black, line width=1.pt},
        level12/.style={draw=cyan!50!blue, line width=1.pt},
        level3/.style={draw=blue!65!black, line width=1.pt},
    ]
    \node at (1.8,8.2) {$\mathrm{Sp}(4)_X^{[12]}$};

    \node at (0,5.55) {$\mathrm{SU}(2)_X^{[1]}$};
    \node at (3.5,5.55) {$\mathrm{SU}(2)_X^{[2]}$};

    \node at (1.75,3.25) {$\mathrm{SU}(2)_X^{[12]}$};
    \node at (7,3.25) {$\mathrm{SU}(2)_X^{[3]}$};

    \node at (4.375,0.85) {$\mathrm{SU}(2)_{X}$};

    \draw[levelsp] (1.75,7.8) -- (1.75,6.65);
    \draw[levelsp] (0,6.65) -- (3.5,6.65);
    \draw[levelsp] (0,6.65) -- (0,5.95);
    \draw[levelsp] (3.5,6.65) -- (3.5,5.95);

    \draw[level12] (0,5.05) -- (0,4.8);
    \draw[level12] (0,4.8) -- (3.5,4.8);
    \draw[level12] (3.5,5.05) -- (3.5,4.8);
    \draw[level12] (1.75,4.8) -- (1.75,3.7);

    \draw[level3] (1.75,2.9) -- (1.75,2.6);
    \draw[level3] (1.75,2.6) -- (7,2.6);
    \draw[level3] (7,2.6) -- (7,2.9);
    \draw[level3] (4.375,2.6) -- (4.375,1.35);

    \node[text=magenta!80!black] at (9.7,6.55)
        {$\Lambda_{\mathrm{Sp}}\sim (5 \div 50)~\Lambda_{12}$};
    \node[text=cyan!50!blue] at (9.7,4.65)
        {$\Lambda_{12} \sim 10^{2 \div 3} \text{~TeV}$};
    \node[text=blue!65!black] at (9.7,2.35)
        {$\Lambda_3 \sim \text{TeV}$};
    \end{tikzpicture}
    \caption{The basic symmetry breaking pattern underlying flavour deconstruction in the electroweak sector. We consider such a multi-scale breaking pattern for each of $X=L$ and $X=R$ symmetry. Note that for $X=R$ the precise setup will be some variation of this sketch: hypercharge is a linear combination of $\rm{U}(1)_R \subset \rm{SU}(2)_R$ and $\rm{U}(1)_{B-L}$, so a more complete setup may (or may not) also feature a deconstruction of $B-L$, and will feature a symmetry breaking step that links $B-L$ with the $\rm{SU}(2)_R$ symmetry.}
    \label{fig:symmetry-breaking}
\end{figure}
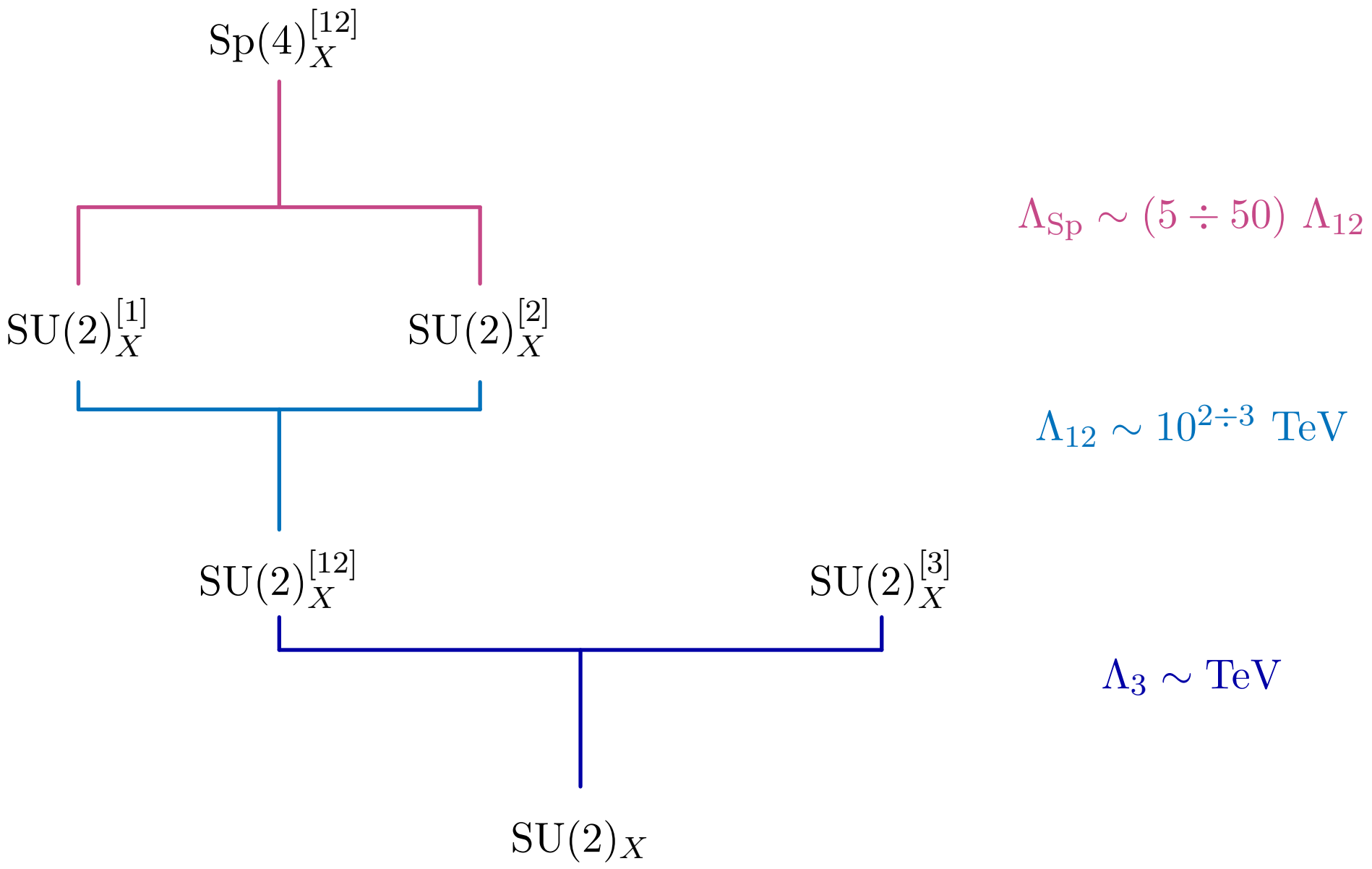

We thus arrive at a general multi-scale picture, in which the hierarchy between the third generation and the others is explained by a non-universal gauge symmetry of the form~\eqref{eq:G3} that is linearly realised at $\Lambda_3 \sim \text{TeV}$, while the hierarchy between the two light generations is explained at $\Lambda_{12} \sim \text{few~} 100$ TeV or higher, constrained in particular by kaon mixing observables. 
We suppose this high-scale step involves a deconstruction of the $H^{[12]}$ group, with $H^{[1]} \times H^{[2]} \xrightarrow{\Lambda_{12}} H^{[12]}$. A further re-unification step might provide the explicit dynamics to actually populate the higher-dimension operators responsible for the first-generation Yukawa couplings, as in Refs.~\cite{Davighi:2022fer,Davighi:2022bqf}, at some even higher scale $\Lambda_{\rm Sp}$ that is related to $\Lambda_{12}$ via the spurions in the 1-2 sector (that is, $y_1/y_2$ and the Cabibbo angle $\lambda$).
This schematic breaking pattern is sketched in Fig.~\ref{fig:symmetry-breaking}.

As we have hinted at, there are many specific models that realise this general paradigm in different ways, with different predictions both for the Yukawa textures and for phenomenology. 
The possibilities were surveyed in Ref.~\cite{Davighi:2023iks}, and some general requirements can be inferred. 
In order to explain the hierarchies in fermion masses, at least a part of the electroweak gauge group must be deconstructed. The option of deconstructing ${\rm SU}(2)_L$ is particularly minimal, with both $|V_{cb}|$ and $y_c / y_t$ being controlled by the same symmetry-breaking spurion. 
The phenomenology was studied in Refs.~\cite{Davighi:2023xqn,Capdevila:2024gki}. 
The option of deconstructing ${\rm U}(1)_R$ or ${\rm SU}(2)_R$,\footnote{An important point, phenomenologically, is that gauging a full ${\rm SU}(2)_R^{[3]}$ symmetry is not so elegant from the point of view of the Yukawa sector, because it enforces tree-level relations like $y_t = y_b$, that would have to be broken by large symmetry-breaking effects that render the bottom Yukawa fine-tuned. This is a key reason why only ${\rm U}(1)_R$ might be deconstructed in phenomenologically favoured specific models, {\em e.g.}~\cite{Davighi:2025cqx}. Nevertheless, in this paper we study the full ${\rm SU}(2)_R^{[3]}$ because, without embedding the ${\rm U}(1)_R$ inside a simple factor, there would be no instanton effects to study. On the other hand, for deconstructed ${\rm SU}(2)_L$, the instanton effects cannot be avoided and are an immediate consequence of flavour deconstruction. } 
in conjunction with deconstructing ${\rm U}(1)_{B-L}$ (needed to explain $|V_{cb}| \ll 1$), emerged as the more natural candidate, viable at a reasonably low mass scale of 3 TeV or so~\cite{Davighi:2023evx,FernandezNavarro:2023rhv,Barbieri:2023qpf}. More complete models can be built from this starting point, that also address the electroweak hierarchy problem via Higgs' compositeness~\cite{Covone:2024elw,Davighi:2025cqx,Pesut:2025ook}. A further deconstruction of the colour group is not warranted purely on the basis of explaining the SM flavour structure, but there may be other motivations for doing so.\footnote{One bottom-up motivation remains the hint of a tension in measurements of lepton flavour universality ratios $R_{D^{(\ast)}}$; theories like `Pati--Salam cubed'~\cite{Bordone:2017bld} and related `4-3-2-1' models~\cite{Greljo:2018tuh,DiLuzio:2018zxy} are of this kind. One top-down motivation is the possibility of `colour-flavour unification'~\cite{Davighi:2022vpl,Davighi:2022qgb,Cordova:2024ypu,Delgado:2026lwj}. It has also been shown that instanton effects can be important in theories with a deconstructed strong force, for example in generating the axion potential where this leads to an unconventional multi-axion phenomenology \cite{FernandezNavarro:2026bvq,FernandezNavarro:2026cyu}.}

We aim to comprehensively explore the phenomenological effects of instantons for the various ${\rm SU}(2)_X$ and ${\rm Sp}(4)_X$ ($X=L, R$) factors that appear in this scheme of breaking patterns, summarised in Fig.~\ref{fig:symmetry-breaking}. 
Based on the considerations of both flavour physics (SM and BSM) and naturalness that we have outlined, we divide our analysis into `low-scale' dynamics (associated to $\Lambda_3$) and `high-scale' dynamics (associated to $\Lambda_{12}$). An interesting feature of the instanton-induced effects is their exponential dependence on the model parameters, such as the well-known $e^{-8\pi^2/g^2}$ leading dependence on the gauge coupling. This has the effect of bringing scales closer together, making the seemingly far-off scale associated with ${\rm U}(2)$-breaking flavour transitions a more pressing concern for phenomenology.

\section{Instantons and baryon number violation} \label{sec:inst}

Having set out the landscape of flavour deconstruction models that form our focus, we are now ready to review the rudiments of instanton calculus that we need to explore their phenomenological effects.

From a field-theoretic point of view, we essentially have three kinds of (simple) non-abelian gauge building blocks:
\begin{itemize}
    \item An ${\rm SU}(2)$ symmetry acting on a single generation of SM fermions;
    \item An ${\rm SU}(2)$ symmetry acting on two generations of SM fermions;
    \item An ${\rm Sp}(4)$ symmetry acting on two generations that are unified together into a fundamental representation of ${\rm Sp}(4)$.
\end{itemize}
The third scenario is similar to the first, but there are group theoretic complications associated with the group's non-minimal rank. We discuss these complications, which depend on the alignment of the vacuum condensate breaking the ${\rm Sp}(4)$, in Appendix~\ref{app:sp4}. 
In this Section, we consider the simpler case of instantons associated with an ${\rm SU}(2)$ gauge factor that is spontaneously broken at some scale $\gtrsim$ TeV; this is enough to illustrate all the essential parts of the formalism.
The second scenario, namely the instanton effects originating from $\mathrm{SU}(2)_{L}^{[12]}$ symmetry, require twice as many fermion zero modes and are therefore more suppressed than the ones from single-family sites; we discuss these briefly in \cref{subsubsec:instantons12}.


An instanton configuration, for gauge group $G$, is classified topologically by the homotopy group $\pi_3(G)$. One way to see this is to impose that the non-abelian gauge field configuration $A(x)$ approaches pure gauge at Euclidean spatial infinity $\cong S^3$ in order to satisfy the finite action requirement. That is, $A|_{r \to \infty} \to g^\dagger dg$, meaning the asymptotic behaviour of $A$ is determined by a map $g:S^3 \to G$. The case $G={\rm SU}(2)$, of primary interest to us in this paper, is particularly simple (while being non-trivial), with $G \cong S^3$ and so $\pi_3 = \mathbb{Z}$, corresponding to the winding number $n$ of the map $g(x)$. That winding number $n$ translates directly to the second Chern number $c_2$ of the gauge field configuration~\eqref{eq:c2}, appropriately filled in to the bulk in a way that minimises the Yang--Mills action (for explicit gauge profiles, see the original references~\cite{tHooft:1976rip,Affleck:1980mp} or {\em e.g.} the lecture notes~\cite{Tong:2005un}), which can be seen for instance via the clutching construction.

The winding number $n$ alone, which topologically classifies the instanton, does not fix its overall scale nor its orientation in ${\rm SU}(2)$ space; there is a freedom to rescale the `size' $\rho$, and to rotate the ${\rm SU}(2)$ instanton in its gauge indices, providing collective coordinates that we eventually integrate over.

Throughout, we assume the successive stages of symmetry breaking are sufficiently well-separated that the instanton contribution associated with each gauge factor can be computed within the corresponding effective theory, with good convergence.
In particular, this requires that the inverse instanton sizes $1/\rho$ dominating the calculation lie sufficiently below the scale at which additional UV dynamics enters, as discussed more towards the end of Appendix~\ref{app:sp4}.
This scale separation is directly motivated by the multi-scale picture suggested by the flavour puzzle, as discussed in \S \ref{sec:dec} (see Fig.~\ref{fig:symmetry-breaking}).

\subsection*{${\rm SU}(2)$ factors }

Now consider the case in which a single SM family is charged under a gauged $\mathrm{SU}(2)^{[i]}_{L,R}$ symmetry, which supplies one chiral zero mode for each of its three quark colours and one for its lepton (of appropriate chirality). 
We assume that any additional charged fermions, which may be needed to generate the light Yukawa couplings (see \S \ref{sec:dec}), are massive vector-like Dirac fermions whose zero modes are saturated by mass insertions. 
We do not consider additional chiral fermions charged under the gauge symmetry, apart from the right-handed neutrino required in the RH scenario.
Saturating the SM chiral zero modes induces the $|\Delta B| = |\Delta L|=1$ dimension-six operator,
\begin{equation}
\mathcal{L}_I \supset C_{[i]}(\Lambda) \mathcal{O}_X^{[i]}+\text { h.c., } \quad\mathcal{O}_X^{[i]}=\epsilon_{a b c}\left(u_X^{a T} \mathsf{C}d_X^b\right)\left[\left(u_X^{c T} \mathsf{C} \ell_X\right)-\left(d_X^{c T}\mathsf{C}\nu_X\right)\right] \,,
\end{equation}
where $\Lambda$ is the symmetry breaking scale of the $SU(2)_{L,R}^{[i]}$ factor and where $ \mathsf{C}$ denotes the charge conjugation matrix. Both terms follow from expanding the weak doublets using $\epsilon_{k l} Q_X^{c k} L_X^l=u_X^c \ell_X-d_X^c \nu_X$. 

We calculate the instanton contribution to the Wilson coefficient (WC) $C_{[i]}$ by assuming the semi-classical approximation for instantons in gauge theories with spontaneous symmetry breaking, following the constrained-instanton formalism~\cite{Affleck:1980mp,Aoki:2026zif}. 
This is an assumption on the gauge coupling being weak enough, which means the 1-instanton action is large, {\em viz.}
\begin{equation} \label{eq:semi-class}
    S_\star= \frac{8\pi^2}{g^2(1/\rho_\star)} \gg 1
\end{equation}
where $\rho_\star$ is a scale that dominates the instanton integral (which we quantify below, see~\eqref{eq:rhostar}). 
As a numerical guide, a somewhat large coupling (compared to the SM gauge coupling values near the TeV, that we match to) of $g(1/\rho_\star)=3$ gives $S_\star\simeq 8.8$. Better semiclassical behaviour is reached for smaller couplings, so this is expected to be a very good approximation.
It means that we keep only the leading one-instanton contribution, with multi-instanton effects being exponentially suppressed.

The Wilson coefficient of the local operator evaluated at the symmetry-breaking scale is then obtained by integrating over the instanton size $\rho$ in the limit of small external momenta, and is given by~\cite{tHooft:1976snw,Morrissey:2005uza,Fuentes-Martin:2014fxa,Bernard:1979qt}
\begin{equation}
C_{[i]}(\Lambda)=\frac{(2 \pi)^4  \mathcal{C}_I}{6g^{4 C_A}} e^{-8 \pi^2 / g^2+i \vartheta_G} \int_0^{\infty} d \rho\,\, \rho(\rho \Lambda)^{\beta_g^{(0)}} \mathcal{R}(\rho)  e^{-\pi^2 \rho^2 \Lambda^2} \prod_{j=1}^{N_{\mathrm{VLF}}}\left(M_j \rho\right)\,.
\label{eq:instantonWC}
\end{equation}
Let us unpack the symbols appearing in this formula, and the various functional dependencies.
First, we have the gauge coupling $g=g_{\rm \overline{MS}}(\Lambda)$, $C_A$ denotes the quadratic Casimir for the adjoint representation, and $\mathcal{C}_I$ is an instanton normalization factor which for ${\rm SU}(2)$ is  given by~\cite{tHooft:1976snw,Bernard:1979qt,Sesma:2024tcd,Csaki:2019vte}
\begin{equation}
\mathcal{C}_I=\frac{\left(8 \pi^2\right)^{2 C_A}}{4 \pi^2} \exp \left[-a_1+\left(N_f-N_s-2\left(C_A-2\right)\right) a_{1 / 2}\right] \,,
\end{equation}
where $a_1 \approx 0.10997$ and $a_{1/2}\approx 0.06254$.
The all-important exponential suppression factor $e^{-8 \pi^2 / g^2}$ is the classical tunnelling amplitude of the Yang--Mills action and $\vartheta_G$ is a possible phase from the vacuum theta angle. The scalar vacuum expectation values (vevs) contribute via $e^{-\pi^2 \Lambda^2 \rho^2}$ and exponentially suppress large instantons.\footnote{More precisely, with the conventions of Appendix~\ref{app:pheno}, we have $\Lambda_3=2v_L$ and $\Lambda_3=v_X$ in the 	left-handed (LH) and right-handed (RH) scenarios, respectively.}
The factor $\frac16$ arises from averaging the four fermion zero modes over the instanton gauge orientation (within the internal $SU(2)$ space), as mentioned above, which we derive in Appendix~\ref{app:sp4} -- see \cref{eq:factor16} and the discussion immediately below it. 

The product factor $\prod_{j=1}^{N_{\rm VLF}} (M_j \rho)$ comes from massive Dirac fermions transforming in the fundamental of the gauged ${\rm SU}(2)$ symmetry, as mentioned above, where $M_j$ denotes the mass of the $j^{\rm th}$ such fermion component. 
These factors correspond to closing fermion lines emanating from the 't Hooft vertex with a mass insertion -- the factor of $\rho$ is then fixed by dimensional analysis~\cite{Cerdeno:2018dqk}.
Here
$N_{\rm VLF}$ denotes the total number of Dirac fundamentals, including multiplicities coming, say, from summing over other gauge indices.

Given the integral~\eqref{eq:instantonWC} is over the instanton size, it is important to account for the running of the gauge coupling with scale. This is accounted for through the factor $(\rho \Lambda)^{\beta_g^{(0)}} \mathcal{R}(\rho)$, where $(\rho \Lambda)^{\beta_g^{(0)}}$ gives the leading one-loop running and $\mathcal{R}(\rho)$ is a 2-loop correction factor. In more detail, recall the beta function of the gauge coupling is defined as
\begin{equation}
    \mu \frac{d g}{d \mu}=-\frac{\beta^{(0)}_g}{16 \pi^2} g^3-\frac{\beta^{(1)}_g}{(16 \pi^2)^2} g^5\,,
\end{equation}
with the one-loop and two-loop contributions given by \cite{Machacek:1983tz,Luo:2002ti}
\begin{equation}
\begin{aligned}
& \beta_g^{(0)}=\frac{11}{3} C_A-\frac{N_f}{3} -\frac{N_s}{6}, \\
& \beta_g^{(1)}=\frac{34}{3} C_A^2-\left(\frac{5}{3} C_A+C_F\right) N_f-\left(\frac{1}{3} C_A+2 C_F\right) N_s\,,
\end{aligned}
\end{equation}
where $C_F$ is the quadratic Casimir for the fundamental representation; $N_f$ and $N_s$ count Weyl fundamental (including VLFs) and complex scalar fundamental multiplets, respectively, including multiplicities from other gauge factors.

The two-loop RG improvement factor $\mathcal{R}(\rho)$ is~\cite{Morris:1984zi,Ringwald:1999ze,Fuentes-Martin:2019bue,FernandezNavarro:2026bvq}
\begin{equation}
    \mathcal{R}(\rho)\equiv \left[1-\frac{\beta_g^{(0)}g^2}{8\pi^2}\ln(\rho \Lambda)\right]^{2C_A-\frac{\beta^{(1)}_g}{2\beta_g^{(0)}}} \,.
\end{equation}
This correction is parametrically small at weak coupling, in line with our semi-classical approximation requirement, since the loop factor multiplies a logarithm $\ln(\rho \Lambda)$ which is typically of order unity. In this semi-classical regime, where $x\equiv\frac{\beta_g^{(0)}g^2\ln(\rho \Lambda)}{(8\pi^2)} \ll 1$, expanding to first order gives
\begin{equation}
  \mathcal R(\rho)
  =(\rho \Lambda)^{\delta^{(1)}}
   \bigl[1+\mathcal O(x^2)\bigr],
  \qquad
  \delta^{(1)}=\frac{g^2}{16\pi^2}
  \left(\beta_g^{(1)}-4C_A\beta_g^{(0)}\right).
  \label{eq:defdelta}
\end{equation}
This means we can consistently absorb the leading two-loop logarithmic improvement into  a shift in the power of $\rho$ appearing in the collective coordinate integral, {\em viz.} $\delta^{(0)} \to \delta^{(0)} + \delta^{(1)}$ where $\delta^{(0)} = \beta_g^{(0)}$. 
If we furthermore assume that all the VLFs have masses $M_j$ satisfying $M_j \rho_\star \ll 1$, where recall $\rho_\star$ is the `typical' instanton scale (that we shall firm up shortly), then we can evaluate the $\rho$ integral in \cref{eq:instantonWC} analytically, giving
\begin{equation} \label{eq:instanton_gamma}
    \boxed{C_{[i]} (\Lambda) \simeq \frac{(2\pi)^4\mathcal C_Ie^{-8\pi^2/g^2+i\vartheta_G}}{12g^{4C_A}\Lambda^2\pi^{2+\beta_g^{(0)}+N_{\rm VLF}+\delta^{(1)}}}\,
  \Gamma\left(\frac{2+\beta_g^{(0)}+N_{\rm VLF}+\delta^{(1)}}{2}\right){}
   \prod_{j=1}^{N_{\rm VLF}}\frac{M_j}{\Lambda}\,,}
\end{equation}
where $\Gamma(z) = \int_0^\infty t^{z-1} e^{-t} dt$ is the usual gamma function.

To close this Section, let us comment on the range of validity of our instanton calculation, summarising the conditions on scales that we have assumed to derive~\eqref{eq:instanton_gamma}. 
This range can be quantified by introducing the typical instanton size contributing to $C_{[i]}$, which we can define as 
\begin{equation}
    \rho_\star\equiv \sqrt{\langle \rho^2 \rangle}\, ,    
\end{equation} 
the root-mean-square radius of the integrand in \cref{eq:instantonWC}. 
Using the shift in \cref{eq:defdelta}, it can be conveniently expressed as
\begin{equation} \label{eq:rhostar}
    \rho_\star \simeq \frac{1}{\pi \Lambda}
    \sqrt{1+\frac{N_{\mathrm{VLF}}+\beta_g^{(0)}+\delta^{(1)}}{2}}\,.
\end{equation}
The validity of our calculation requires the following two conditions be fulfilled:
\begin{enumerate}
    \item Recall the semiclassical approximation requires $S_\star=8\pi^2/g^2(1/\rho_\star) \gg1$, as discussed around~\eqref{eq:semi-class}. 
    \item VLF masses satisfy $M_j \rho_\star \ll 1$.\footnote{As a numerical illustration, for $\rm{SU}(2)$, with one SM family, two scalars and one VLF transforming as a fundamental under $G$ and as a triplet under another gauge factor, this condition implies $M_j \ll 1.5\Lambda$.} For $M_j \rho_\star \sim 1$, we would have to include the massive determinant of $M_j$ in the calculation, obtained by integrating out the VLF in the instanton background \cite{Dunne:2005te}. In the limit $M_j \rho_\star \gg 1$, the VLF should be removed from the calculation as it effectively decouples. In the absence of VLFs or in the limit where $M_j \rho_\star \ll 1$, the typical mass $M$ of scalars and gauge bosons charged under $G$ should also satisfy $M\rho_\star \ll1$. 
\end{enumerate}

\subsection*{${\rm Sp}(4)$ factors }

We have thus illustrated the basic instanton calculation used to obtain $B$-violating effective operators in the effective field theory (EFT), using the building block $\mathrm{SU}(2)_{L,R}^{[i]}$, which is the simplest group exhibiting 4-d instantons on an $S^4$ spacetime (the 1-point compactification of Euclidean flat space).
As mentioned at the beginning of this Section, we are also interested in deep UV dynamics where the light two fermion families are unified into the fundamental representation of an $\rm{Sp}(4)_{L/R}$ gauge symmetry. 
For that case, the integral over collective coordinates is a little more involved; essentially, there are different choices of subgroup ${\rm SU}(2) \subset {\rm Sp}(4)$ along which we can orient the instanton, which need to be summed over (in addition to summing over the residual ${\rm SU}(2)$ rotation within that `plane', that we already discussed). Moreover, for our flavour deconstruction models, there are symmetry-breaking condensates that break ${\rm Sp}(4)$, picking out particular preferred ${\rm SU}(2)$ subgroups, which must also be taken into account when performing the instanton integral analogous to~\eqref{eq:instantonWC}.
In particular, different orientations of these vevs will give rise to different flavour structures for the resulting Wilson coefficients generated at the matching scale, as well as different scalar suppression exponential factors. We relegate the details of this calculation to Appendix~\ref{app:sp4}.

\section{Phenomenology}
\label{subsec:pheno}

We now turn to the phenomenology induced by the baryon-number-violating operators that get generated, at both the low ($\Lambda_3$) and high ($\Lambda_{12}$) scales,  by the instantons coming from the flavour-deconstructed gauge dynamics.

\subsection{Working assumptions and methodology}

Throughout this work, we assume that the successive symmetry-breaking scales are well-separated. This is a common feature of multi-scale flavour models, in which this separation is directly tied to the origin of the SM mass hierarchies. Moreover, it will allow us to evaluate the instanton contribution from each site in the symmetry-breaking chain independently of the previous and next breaking step. We briefly comment on this working assumption at the end of Appendix \ref{app:sp4}.

We further note that, for the instanton operators considered here, we expect the strongest bounds to come from $|\Delta B|=1$ nucleon decay~\cite{Fuentes-Martin:2014fxa,Gisbert:2024sjw}. Direct collider processes such as $ud\to\bar u e^+$ could in principle probe the same light-quark coefficients, but the sensitivity is much weaker. Crucially, since perturbative SM interactions conserve baryon number, contributions from the instanton operators to dilepton Drell--Yan, electroweak precision observables and neutral-meson mixing require at least two insertions with opposite $\Delta B$. These corrections carry two instanton suppression factors and are subleading in the scenario we consider. Therefore, the most important complementary phenomenology to these $|\Delta B|=1$ processes is related to the heavy gauge bosons arising from the spontaneous breaking of flavour deconstructed gauge symmetries. We will consequently include the electroweak precision and Drell--Yan bounds on these particles as well. These bounds are computed in Appendix~\ref{app:pheno} and included in the summary plots, Figs.~\ref{fig:pheno_lowscale} and~\ref{fig:pheno_highscale}.

We now introduce more precisely our treatment of the $\Delta B=1$ phenomenology relevant for our models. The instanton vertex $C_{[i]}(\Lambda)$ and the flavour rotations fix the baryon-number-violating (BNV) coefficients at the symmetry breaking scale $\Lambda$. For $i=1,2$, the gauge evolution from $\Lambda_{12}$ to $\Lambda_3$ is already included in $C_{[i]}(\Lambda_3)$. Between the scales $\Lambda_3 \sim$ few TeV and $\mu_{\rm EW} \sim 100$ GeV, Yukawa interactions mix operators of different flavour and chirality and generate light-quark operators. We retain the relevant one-loop logarithms~\cite{Alonso2014BNVRGE} and, where needed, the two-loop logarithms~\cite{Banik2026BNVRGE}, including the iterated one-loop contributions. We also use the notation $L\equiv\ln(\Lambda_3/\mu_{\rm EW})$. 

We match onto the low energy effective theory (LEFT) at tree level at the scale $\mu_{\rm EW}$ ~\cite{Jenkins2018LEFTMatching}. Since the one-loop QCD anomalous dimension is universal for the dimension-six BNV operators considered here, we factor out their leading-logarithmic QCD evolution from $\Lambda_3$ to $\mu_{\rm had}=2\,\mathrm{GeV}$ across the top and bottom thresholds, and denote this evolution factor by $\mathcal R_{\rm QCD}\equiv
\mathcal R_{\rm QCD}(\mu_{\rm had},\Lambda_3)$~\cite{Alonso2014BNVRGE,Jenkins:2017dyc}. As discussed below, we additionally include logarithmically enhanced contributions from SM charged-current interactions below the electroweak scale for second-family instantons. Finite electroweak matching corrections and QED running are neglected. In deriving the bounds from proton decay, electroweak precision observables (EWPOs) and Drell--Yan measurements, we neglect the running of the SM electroweak gauge couplings from $m_t$ to $\Lambda_3$. For the instanton bounds, we retain the one-loop running of the gauge couplings between successive symmetry-breaking
scales. Combining the resulting WCs with hadronic form factors and lattice matrix elements provides the nucleon decay amplitudes.

\subsection{Observables: proton and neutron decays }
\label{subsec:nucleon-observables}

Consider the decay $B\to M\bar f$, where $B=p,n$, $f=\ell, \nu$ and $M$ is a pseudoscalar
meson. The matrix element
$\langle M|\epsilon_{abc}(q_{X}^{aT}\mathsf{C}q_{X}^{b})
q_{Y}^{c}|B\rangle$ is described by two form factors,
$W_{0}^{XY}$ and $W_{1}^{XY}$, multiplying the momentum-independent and momentum-dependent tensor structures, respectively. Neglecting the lepton mass, only $W_{0}^{XY}(q^2=0)$ contributes, and the amplitude for a given decay can be written
\begin{equation}
    \mathcal A_{Y}(B\to M\bar f)
    = \sum_{I}\sum_{X=L,R} W_{0,I}^{XY}(B\to M)\,C^{XY}_{If}\, ,
\end{equation}
where the sum over $I=(q_1q_2)q_3$ runs over all quark flavour combinations and where $C^{XY}_{If}$ is the LEFT WC obtained after matching and running down to the hadronic scale $\mu_{\rm had}=2\,\mathrm{GeV}$, with the appropriate flavour structure $(If)$ to induce the decay $B \to M \bar{f}$. Neglecting lepton masses, the full decay rate is then given by
\begin{equation}
    \Gamma(B\to M\bar f)
    = \frac{m_B}{32\pi}
       \left(1-\frac{m_M^2}{m_B^2}\right)^2
       \left(|\mathcal A_L|^2+|\mathcal A_R|^2\right).
\end{equation}
For cases with an unobserved neutrino in the final state, we sum the widths over neutrino mass eigenstates. Considering three light neutrinos with unitary mixing, this removes the dependence on the leptonic mixing matrix in the inclusive rate. In the following, we also keep the meson masses and neglect the masses of the electron, muon and active neutrinos, including in the $p\to K^0\mu^+$ channel. The relevant form factors for our analysis are given in \cref{tab:pheno-W}, and we use the experimental bounds reported in \cref{tab:pheno-lifetime-limits}.

\begin{table}[htbp]
\centering
\begin{tabular}{llrr}
\hline
Transition & Quark flavour $I$
  & $W_0^{LL}=W_0^{RR}$ & $W_0^{RL}=W_0^{LR}$ \\
\hline
$p\to\pi^0$ & $(ud)u$
  & $+0.107(10)(6)(18)$
 & $-0.112(11)(14)(18)$ \\
$p\to K^+$ & $(ud)s$
 & $+0.1006(80)(60)(46)$
 & $-0.109(10)(8)(14)$ \\
 & $(us)d$
 & $+0.0284(30)(17)(12)$
 & $-0.0398(31)(20)(52)$ \\
 & $(ds)u$
 & $-0.0717(54)(41)(35)$
 & $-0.0443(35)(26)(27)$ \\
$p\to K^0$  & $(us)u$ & $+0.0430(38)(12)(19)$ & $+0.0854(57)(55)(90)$ \\
\hline
\end{tabular}
\caption{Hadronic form factors $W_0(0)$ in $\mathrm{GeV}^2$, renormalized in $\overline{\mathrm{MS}}$ at $\mu_{\rm had}=2\,\mathrm{GeV}$~\cite{Yoo2021Lattice}. The three uncertainties are statistical, from excited states and from the continuum extrapolation, respectively. The $\pi^0$ entries are obtained from those for $\pi^+$ by isospin symmetry.}
\label{tab:pheno-W}
\end{table}

For $p\to\pi^0\ell^+$ decays, the $RR$ and $LR$ coefficients contribute to the same amplitude,
\begin{equation}
    \mathcal A_R(p\to\pi^0\ell^+)
    = \left(0.107\,C^{RR}_{udu\ell}
           -0.112\,C^{LR}_{udu\ell}\right)\mathrm{GeV}^2 \,,
    \label{eq:pheno-ppi}
\end{equation}
and similarly for the LH amplitude with the replacement $L\leftrightarrow R$. For $p\to\pi^+\bar\nu_\alpha$, both the $LL$ and $RL$ operators contribute with quark flavour structure $(ud)d$. In the isospin limit, their form factors are $\sqrt{2}$ times the corresponding $p\to\pi^0$ entries in \cref{tab:pheno-W}~\cite{Yoo2021Lattice}, and the amplitude is given by
\begin{equation}
    \mathcal A_L(p\to\pi^+\bar\nu_\alpha)
    \simeq \left(0.151\,C^{LL}_{udd\alpha}
                       -0.159\,C^{RL}_{udd\alpha}\right)
           \mathrm{GeV}^2 \,.
    \label{eq:pheno-ppi-nu}
\end{equation}
If an RH neutrino overlaps with a light mass eigenstate $N$, the
corresponding RH amplitude follows by $L\leftrightarrow R$. Isospin also relates the proton and neutron pion modes through~\cite{Aoki2017Lattice}
\begin{equation}
    \Gamma(n\to\pi^-\ell^+)\simeq 2\,\Gamma(p\to\pi^0\ell^+) \,,
    \qquad
    \Gamma(n\to\pi^0\bar\nu_\alpha)
    \simeq \tfrac12\,\Gamma(p\to\pi^+\bar\nu_\alpha) \,.
\end{equation}
The stronger pion bound comes from $p\to\pi^0\ell^+$ for a charged lepton and from $n\to\pi^0\bar\nu$ for a neutrino.

For the kaon channel, the LH amplitude for $p\to K^0\ell^+$ is
\begin{equation}
    \mathcal A_L(p\to K^0\ell^+)
    \simeq \left(0.0430\,C^{LL}_{usu\ell}
                +0.0854\,C^{RL}_{usu\ell}\right)\mathrm{GeV}^2 \,,
\label{eq:pheno-pk0l}
\end{equation}
and similarly for the RH amplitude with the replacement $R\leftrightarrow L$. For the neutrino channel, the proton and neutron probe different combinations of the same coefficients,
\begin{align}
    \mathcal A_L(p\to K^+\bar\nu_\alpha)
    &= W_{0,(ud)s}^{LL}\,C^{LL}_{uds\alpha}
     + W_{0,(us)d}^{LL}\,C^{LL}_{usd\alpha}
     + W_{0,(ud)s}^{RL}\,C^{RL}_{uds\alpha}
     + W_{0,(us)d}^{RL}\,C^{RL}_{usd\alpha},
    \nonumber\\
    \mathcal A_L(n\to K^0\bar\nu_\alpha)
    &= W_{0,(ud)s}^{LL}\,C^{LL}_{uds\alpha}
     - W_{0,(ds)u}^{LL}\,C^{LL}_{usd\alpha}
     + W_{0,(ud)s}^{RL}\,C^{RL}_{uds\alpha}
     - W_{0,(ds)u}^{RL}\,C^{RL}_{usd\alpha}\,,
    \label{eq:pheno-kaon}
\end{align}
where $\alpha$ labels the neutrino flavour, and the neutron form factors follow from the proton ones by isospin~\cite{Aoki2017Lattice}. In the case where the only operators contributing to the kaon channel satisfy $C^{LL}_{uds\alpha}=C^{LL}_{usd\alpha}\equiv C_K^{[i]}$ at
$\mu_{\rm had}$, such as in the scenario we will consider below, \cref{eq:pheno-kaon} gives
$\Gamma(n\to K^0\bar\nu_\alpha)/\Gamma(p\to K^+\bar\nu_\alpha)\simeq1.8$. Although the ratio favours the neutron, the proton channel is experimentally better constrained and hence provides the stronger bound. In the presence of RH rotations however, the neutron channel can dominate. See the discussion in \cref{sec:su2r3} \cite{Abe2014ProtonKaon,Yamauchi2025NeutronKaon}.
\begin{table}[tbp]
\centering
\small
\setlength{\tabcolsep}{4pt}
\begin{tabular}{@{}lclc@{}}
\hline
Process & Observed limit [yr] & Ref  \\
\hline
$p\to\pi^0(e^+,\mu^+)$ & $(2.4,1.6)\times10^{34}$
  & \cite{SK2020PionLeptons} \\
$p\to K^0 e^+$ & $1.0\times10^{33}$
  & \cite{SK2005KaonModes}  \\
$p\to K^0\mu^+$ & $3.6\times10^{33}$
  & \cite{SK2022MuonKaon}  \\
$p\to K^+\bar\nu$ & $5.9\times10^{33}$
  & \cite{Abe2014ProtonKaon}  \\
$p\to\pi^+\bar\nu$ & $3.5\times10^{32}$
  & \cite{Jung2026NeutrinoPion}  \\
\hline
$n\to\pi^-(e^+,\mu^+)$ & $(5.3,3.5)\times10^{33}$
  & \cite{SK2017ChargedMeson}  \\
$n\to K^0\bar\nu$ & $7.8\times10^{32}$
  & \cite{Yamauchi2025NeutronKaon}  \\
$n\to\pi^0\bar\nu$ & $1.4\times10^{33}$
  & \cite{Jung2026NeutrinoPion}  \\
\hline
\end{tabular}
\caption{Observed lower limits on partial lifetimes from Super-Kamiokande at $90\%$ confidence level (CL). The limits on single-nucleon decays involving $\bar{\nu}$ are inclusive in light neutrino flavour.
For $p\to K^+\bar\nu$ we use the published limit, while a preliminary SK update gives $8.2\times10^{33}\,\mathrm{yr}$~\cite{Takenaka2019NuPhys}.}
\label{tab:pheno-lifetime-limits}
\end{table}

\subsection{Low scale phenomenology (\texorpdfstring{$\Lambda_3$}{Lambda 3})}
We begin our phenomenological analysis by considering low-scale scenarios in which either $\mathrm{SU}(2)_L^{[3]}$ or $\mathrm{SU}(2)_R^{[3]}$ is broken at $\Lambda_3 \sim \mathrm{TeV}$, and we remain agnostic about the origin of these gauge symmetries in the UV. In each case, we examine how flavour rotations and loop corrections allow instanton operators involving only third-family fermions to mediate nucleon decay, and identify the channels providing the strongest constraints.

\subsubsection{\texorpdfstring{$\mathrm{SU}(2)_L^{[3]}$}{SU(2)L[3]} instantons}
\label{sec:su2l3}

We will first compute the instanton effects coming from an $\mathrm{SU}(2)_L^{[3]}$ factor, which appears in a low scale scenario where 
\begin{equation}
    \mathrm{SU}(2)_{L}^{[12]} \times \mathrm{SU}(2)_{L}^{[3]}  \xrightarrow{\Lambda_3} \mathrm{SU}(2)_{L}\,.
    \label{eq:su2l-low-breaking}
\end{equation}
This model of flavour was considered in Refs.~\cite{Davighi:2023xqn,Capdevila:2024gki}.
The operator induced by an $\mathrm{SU}(2)_L^{[3]}$ instanton is
\begin{equation}
 \mathcal O_L^{[3]}=\epsilon_{abc}(t_L^{\prime aT}\mathsf{C}b_L^{\prime b})
 \big[(t_L^{\prime cT}\mathsf{C}\tau_L)-(b_L^{\prime cT} \mathsf{C} \nu_{\tau L})\big]\,,
 \label{eq:su2l-third-vertex}
\end{equation}
where the primed fields are gauge eigenstates and $C_{[3]}(\Lambda_3)$ is given by \cref{eq:instantonWC}. Since the $\tau$ is heavier than the proton and the neutron, the decay $p,n\to M\tau^+$ is kinematically forbidden. A direct decay into $e^+$ or $\mu^+$ would require charged-lepton mixing, which we neglect in this analysis.\footnote{An off-shell $\tau^+$ can nevertheless mediate $p\to\pi^+\bar\nu_\tau$ when the charged vertex contains three light quarks~\cite{Marciano:1994bg,Hou:2005iu,Fuentes-Martin:2014fxa,Heeck:2024jei}. In the two exact left-handed alignments considered below, the tree-level $uud\tau$ coefficient vanishes.}
The neutral term couples directly to $\nu_{\tau L}$, and will therefore provide the leading phenomenology.

For the quark fields, we write $u'_L=U_u u_L$ and $d'_L=U_d d_L$, with $V=U_u^\dagger U_d$. To mediate $p\to K^+\bar\nu_\tau$ at tree level, the $t'_L$ field in \cref{eq:su2l-third-vertex} must supply a $u_L$, while the two $b'_L$ fields must supply a $d_L$ and an $s_L$ \cite{Fuentes-Martin:2014fxa}. For either ordering of the down-type quarks, the coefficient is therefore $-C_{[3]}(\Lambda_3)(U_u)_{3u}(U_d)_{3d}(U_d)_{3s}$, and its magnitude depends on how the two quark sectors share the CKM rotation. We consider two limiting choices for the third-family quark doublet at $\Lambda_3$, typically referred to as `up-alignment' and `down-alignment' in the literature. These are defined by
\begin{equation}
 \left.\binom{t'_L}{b'_L}\right|_{\rm up}
 = \binom{t_L}{\sum_j V_{tj}\,d_{Lj}},
 \qquad
 \left.\binom{t'_L}{b'_L}\right|_{\rm down}
 = \binom{\sum_k V_{kb}^{*}\,u_{Lk}}{b_L}.
 \label{eq:su2l-alignments}
\end{equation}
In the up-aligned scenario, the two $b'_L$ fields supply $d_L$ and $s_L$ with $V_{td}V_{ts}$. For down-alignment, $t'_L$ gives a $u_L$ with a factor $V_{ub}^*$. 

\begin{figure}[tbp]
\centering
\resizebox{.95\linewidth}{!}{%
\begin{tikzpicture}[
  x=1cm, y=1cm, font=\small, line cap=round, line join=round,
  fermion/.style={draw=black!80, line width=.65pt},
  projection/.style={circle, draw=teal!65!black, fill=white,
                     line width=.85pt, inner sep=0pt, minimum size=5pt},
  higgs/.style={draw=orange!65!black, line width=.8pt,
                dash pattern=on 3pt off 2pt}]

\foreach \panel/\offset/\topField/\bottomField in
    {1/0/t_L/b'_L, 2/6.95/t'_L/b_L}{
  \begin{scope}[xshift=\offset cm]

    \node[circle, draw=black!80, fill=black!7, line width=.85pt,
          minimum size=12mm, inner sep=0pt] (I) at (0,0)
          {\Large $\mathcal I$};
    \node[below=3pt, xshift=-3pt, align=center] at (I.south)
         {$\mathrm{SU}(2)_L^{[3]}$\\[-1pt]instanton};

    \foreach \bearing/\level/\external in
        {58/1.50/u_L, 20/.50/d_L, -20/-.50/s_L, -58/-1.50/\nu_{\tau L}}{
      \draw[fermion] (I.\bearing)
        .. controls +(\bearing:.58) and +(-.55,0) .. (1.70,\level)
        -- (4.94,\level) node[right=2pt, inner sep=1pt] {$\external$};
    }
    \foreach \level/\field in
        {1.50/\topField, .50/\bottomField, -.50/\bottomField}
      \node[above=.3pt] at (1.65,\level) {$\field$};

    \ifnum\panel=1\relax
      \def\higgsLoops{1.50/-1/d_{Rj}}
      \def\ckmProjections{.50/V_{td},-.50/V_{ts}}
      \def\weightSide{-1}
      \def\panelTitle{\textbf{(a)} Exact up alignment}
    \else
      \def\higgsLoops{.50/1/u_{Rj},-.50/-1/u_{Rk}}
      \def\ckmProjections{1.50/V_{ub}^{*}}
      \def\weightSide{1}
      \def\panelTitle{\textbf{(b)} Exact down alignment}
    \fi

    \foreach \level/\bend/\internal in \higgsLoops {
      \draw[higgs] (2.57,\level)
        .. controls +(0,{.83*\bend}) and +(0,{.83*\bend}) .. (4.27,\level);
      \node[font=\footnotesize] at (3.42,{\level+.28*\bend}) {$H^\pm$};
      \node at (3.42,{\level-.28*\bend}) {$\internal$};
      \foreach \xpos in {2.57,4.27}
        \fill (\xpos,\level) circle (1.5pt);
    }
    \foreach \level/\weight in \ckmProjections {
      \node[projection] at (3.42,\level) {};
      \node[text=teal!65!black]
        at (3.42,{\level+.32*\weightSide}) {$\weight$};
    }
    \node at (2.50,-1.96) {\panelTitle};
  \end{scope}
}
\end{tikzpicture}%
}
\caption{Contribution of the neutral $\mathrm{SU}(2)_L^{[3]}$ instanton vertex to $p\to K^+\bar\nu_\tau$. The dashed lines denote the charged components of the SM Higgs doublet. Internal quark flavours $j$ and $k$ are summed. In (a), the $t_L\to u_L$ conversion gives $(X_d)_{tu}$, while in (b), the two conversions $b_L\to d_L$ and $b_L\to s_L$ give $(X_u)_{bd}(X_u)_{bs}$. Panel (b) shows the iterated one-loop contribution (the $4L^2$ term), while the two-loop term (the $2L$ term) is obtained from the same diagram by reconnecting the dashed Higgs lines across the two quark legs to form an ``X".}
\label{fig:third-family-flavour-conversion}
\end{figure}
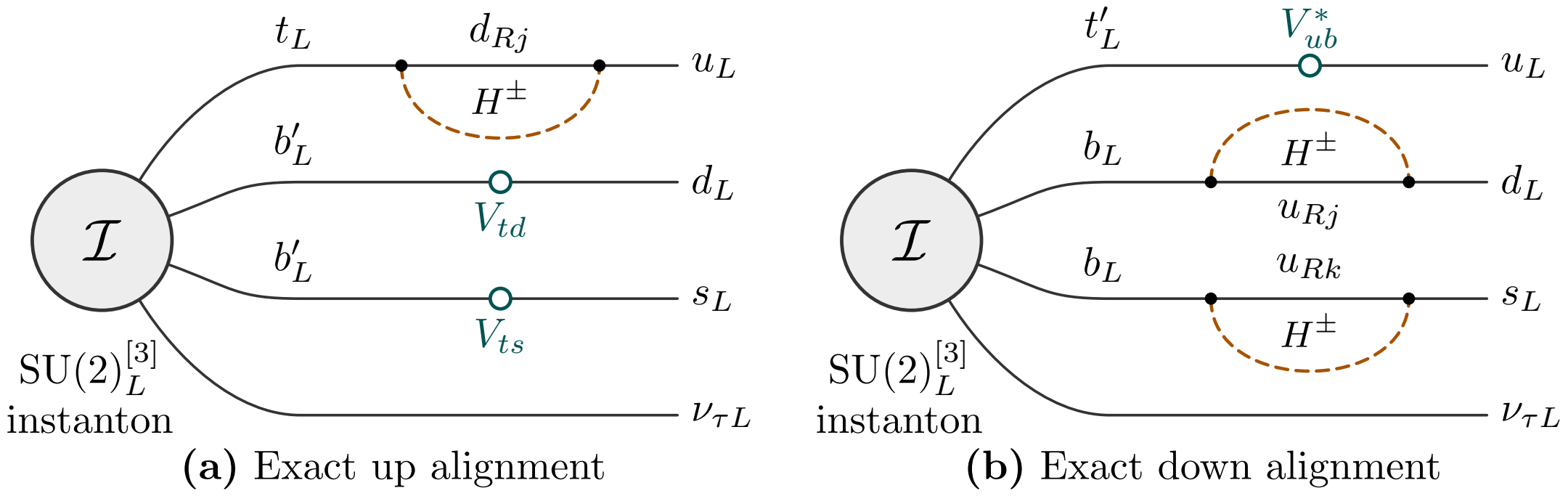

The tree-level kaon coefficient therefore vanishes in both limits. The leading local contribution requires one radiative flavour conversion ($t_L\to u_L$) for up-alignment, and two conversions ($b_L\to d_L$ and $b_L\to s_L$) for down-alignment. Both these contributions are illustrated diagrammatically in \cref{fig:third-family-flavour-conversion}. To quantify these effects, we define $L=\ln(\Lambda_3/\mu_{\rm EW})$ as mentioned above, and define the matrices
\begin{equation}
 X_d \equiv V\,\mathrm{diag}(y_d^2,y_s^2,y_b^2)\,V^\dagger
 \qquad \text{and} \qquad
 X_u \equiv V^\dagger\,\mathrm{diag}(y_u^2,y_c^2,y_t^2)\,V \,,
\end{equation}
whose off-diagonal entries control flavour conversion among left-handed up-type and down-type quarks, respectively. At scale $\mu_{\rm had}$, the two orderings have a common coefficient, $C^{LL}_{uds\tau}=C^{LL}_{usd\tau}\equiv C_K^{[3]}$. Keeping the logarithmic contributions, we obtain ~\cite{Alonso2014BNVRGE,Gisbert:2024sjw,Banik2026BNVRGE}
\begin{equation}
 C_K^{[3]}
 \simeq \mathcal R_{\rm QCD}C_{[3]}(\Lambda_3)\begin{cases}
 \displaystyle \frac{2L}{16\pi^2}\,(X_d)_{tu}V_{td}V_{ts}
       & \text{(up-alignment)},\\[5pt]
 \displaystyle -\frac{4L^2+2L}{(16\pi^2)^2}\,V_{ub}^*(X_u)_{bd}(X_u)_{bs}
       & \text{(down-alignment)}.
 \end{cases}
 \label{eq:su2l-third-kaon}
\end{equation}
For down-alignment, applying the one-loop flavour conversion to each bottom quark gives the $4L^2$ term, while the two-loop anomalous dimension of $Q_{qqq\ell}$ also changes both flavours directly and gives the $2L$ term~\cite{Banik2026BNVRGE}. Notice that, at the matching scale $\Lambda_3 \sim \mathcal{O}(10)\,\mathrm{TeV}$, the amplitude in the down-aligned scenario is larger despite its additional loop suppression, since $(X_u)_{bj}\simeq y_t^2V_{tb}^*V_{tj}$, while the up-type conversion comes with $(X_d)_{tu}\simeq y_b^2V_{tb}V_{ub}^*$ \cite{Beneito:2025fzf}. If we assume either exact up- or down-alignment, the 
\begin{equation}
    p\to K^+\bar\nu
\end{equation}
channel gives the strongest bound. 
The same channel with a pion carries an additional suppression factor $|V_{td}/V_{ts}|$, and is subleading, with a width of about one tenth of that of the kaon channel.

We show these constraints later in Fig.~\ref{fig:pheno_lowscale}, \S \ref{sec:discussion}, in which we discuss all the results together. There, we can compare how the $p \to K^+ \bar\nu$ bounds coming from the $\Lambda_3$ dynamics complement known bounds on the flavour deconstruction gauge bosons, and also complement BNV constraints from the $\Lambda_{12}$ dynamics that we will compute in \S \ref{sec:Lambda12}.

We stress that the assumption of exact up- or down-alignment provides two very conservative scenarios, when it comes to instanton phenomenology. Indeed, for generic quark flavour rotations, the instanton operator mediates proton decay already at tree level, thereby avoiding the one-loop (two-loop) suppression characteristic of exact up (down) alignment and potentially leading to considerably stronger constraints.\footnote{That said, small departures from either exact alignment limit can nevertheless lead to destructive interference between flavour rotations and loop induced flavour changes. This suppression occurs for very specific (hence tuned) choices of quark flavour rotations, and is generally absent for generic rotations between exact up- and down-alignment. Moreover, owing to the exponential dependence of the instanton amplitude on the gauge coupling, even sizeable suppressions in the decay rate typically translate into modest shifts in the corresponding coupling bound.} For instance, the kaon amplitude is particularly sensitive to departures from up alignment: 
a $u_L$ component of $t'_L$ as small as $|(U_u)_{3u}|\sim 10^{-7}$ gives a tree-level contribution comparable to the loop contribution. The pion-to-kaon ratio, in turn, depends on the relative $d_L$ and $s_L$ components of $b'_L$.
Notice that away from exact up- or down-alignment, when the tree-level amplitudes dominate, $n\to\pi^0\bar\nu_\tau$ can give the leading bound depending on the quark rotations, as the experimental lower limit on the neutron channel is four times that on the corresponding proton channel~\cite{Aoki2017Lattice,Jung2026NeutrinoPion}.

\subsubsection{\texorpdfstring{$\mathrm{SU}(2)_R^{[3]}$}{SU(2)R[3]} instantons}
\label{sec:su2r3}

We now turn to models in which a group related to hypercharge symmetry is flavour-deconstructed, and consider instanton effects coming from the low-scale ($\Lambda_3$) breaking step. 
Note that deconstructing hypercharge alone, as per Refs.~\cite{Davighi:2023evx,FernandezNavarro:2023rhv}, does not give rise to instanton effects at all. To explore instanton effects associated with the right-handed third-generation fermions, we should embed ${\rm U}(1)_R^{[3]}$ inside an ${\rm SU}(2)_R^{[3]}$ factor -- a symmetry factor that has appeared in explicit flavour deconstruction models from the literature, such as the `Pati--Salam cubed' model~\cite{Bordone:2017bld}. Even then, we need to make a choice for how this links with a group acting on the light generations. We here take a minimal choice, similar to that in~\cite{Covone:2024elw}, in which only a ${\rm U}(1)$ symmetry acts on the light generations:
\begin{equation}
\mathrm{U}(1)_{X} \times \mathrm{SU}(2)_R^{[3]} \xrightarrow{\Lambda_3} \mathrm{U}(1)_Y\,,
 \label{eq:su2r-low-breaking}
\end{equation}
where $X\equiv Y^{[12]}+\frac12 (B-L)^{[3]}$. Since we will be computing effects coming from the ${\rm SU}(2)_R^{[3]}$ instantons, the particular choice of symmetry in the $[12]$ fermion sector will not make a significant difference to the results of this Section.

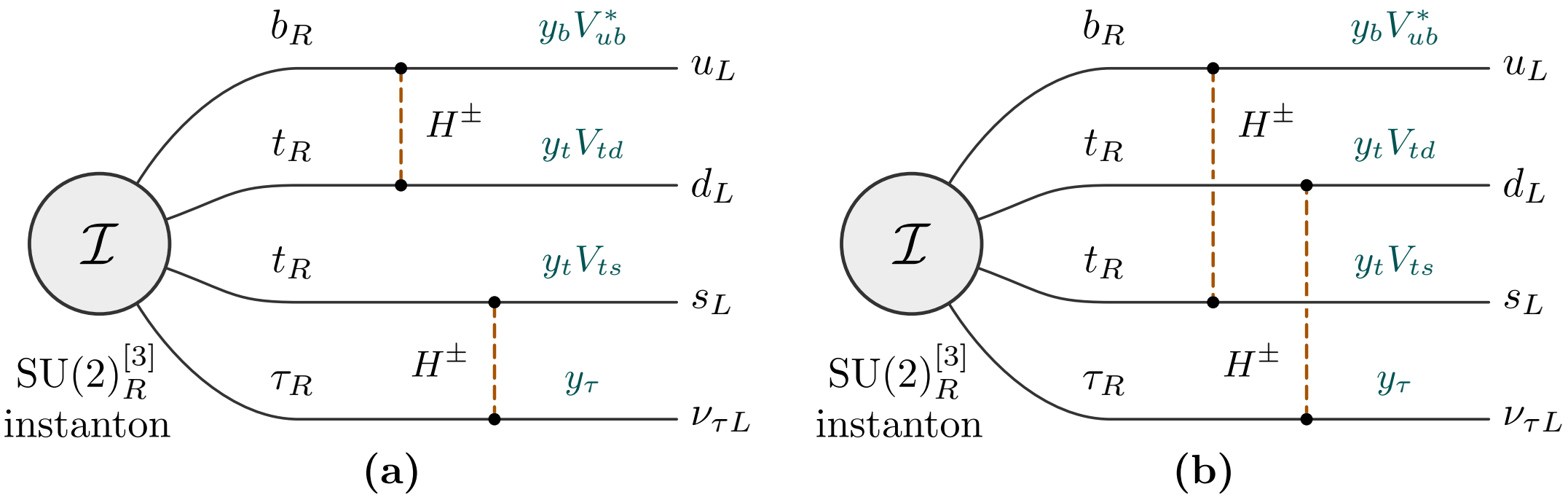
\begin{figure}[tbp]
\centering
\resizebox{.95\linewidth}{!}{%
\begin{tikzpicture}[
  x=1cm, y=1cm, font=\small, line cap=round, line join=round,
  fermion/.style={draw=black!80, line width=.65pt},
  higgs/.style={draw=orange!65!black, line width=.8pt,
                dash pattern=on 3pt off 2pt},
  coupling/.style={font=\footnotesize, text=teal!65!black}]

\foreach \panel/\offset/\topB/\topTau in
    {a/0/.50/-.50, b/6.95/-.50/.50}{
  \begin{scope}[xshift=\offset cm]
    \node[circle, draw=black!80, fill=black!7, line width=.85pt,
          minimum size=12mm, inner sep=0pt] (I) at (0,0)
          {\Large $\mathcal I$};
    \node[below=3pt, xshift=-3pt, align=center] at (I.south)
         {$\mathrm{SU}(2)_R^{[3]}$\\[-1pt]instanton};

    \coordinate (B)  at (2.58, 1.50);
    \coordinate (Bt) at (2.58,\topB);
    \coordinate (T)  at (3.38,-1.50);
    \coordinate (Tt) at (3.38,\topTau);
    \draw[higgs] (B) -- (Bt);
    \draw[higgs] (T) -- (Tt);
    \node[right=2pt, font=\footnotesize] at (2.58, 1.05) {$H^\pm$};
    \node[left=2pt,  font=\footnotesize] at (3.38,-1.00) {$H^\pm$};

    \foreach \bearing/\level/\heavy/\light/\weight in {
        58/1.50/b_R/u_L/{y_b V_{ub}^{*}},
        20/.50/t_R/d_L/{y_t V_{td}},
       -20/-.50/t_R/s_L/{y_t V_{ts}},
       -58/-1.50/\tau_R/{\nu_{\tau L}}/{y_\tau}}{
      \draw[white, line width=3pt] (2.40,\level) -- (3.56,\level);
      \draw[fermion] (I.\bearing)
        .. controls +(\bearing:.58) and +(-.55,0) .. (1.70,\level)
        -- (4.94,\level) node[right=2pt, inner sep=1pt] {$\light$};
      \node[above=2pt] at (1.65,\level) {$\heavy$};
      \node[coupling, above=2pt] at (4.14,\level) {$\weight$};
    }
    \foreach \vertex in {B,Bt,T,Tt} \fill (\vertex) circle (1.5pt);
    \node at (2.50,-1.96) {\textbf{(\panel)}};
  \end{scope}
}
\end{tikzpicture}%
}
\caption{Contribution of the charged $\mathrm{SU}(2)_R^{[3]}$ instanton vertex to $p\to K^+\bar\nu_\tau$ in exact right-handed alignment. The dashed lines denote the charged components of the SM Higgs doublet. Both contractions carry the same suppression factor $y_t^2y_by_\tau V_{ub}^{*}V_{td}V_{ts}$, and contribute to the kaon channel through Eq.~(\ref{eq:aligned-r-kaon3}).}
\label{fig:pheno-Higgs}
\end{figure}

For this scenario, 
the operator induced by an $\mathrm{SU}(2)_R^{[3]}$ instanton is
\begin{equation}
    \mathcal O_R^{[3]}
    =\epsilon_{abc}
    \left(t_R^{\prime aT}\mathsf{C} b_R^{\prime b}\right)
    \left[
        \left(t_R^{\prime cT}\mathsf{C}\tau_R^\prime \right)
        -\left(b_R^{\prime cT}\mathsf{C}\nu^\prime _{ 3R}\right)
    \right]\,,
\end{equation}
where all fields are gauge eigenstates and $\nu_{3R}^\prime $ is the right-handed neutrino. We first assume the RH flavour rotations to vanish (and hence drop the prime) and $\nu_{3R}$ to be too heavy for nucleon decay \cite{Hou:2005iu,Gisbert:2024sjw}. The first operators with three light quarks arise then at next-to-leading order in SMEFT running, either through two successive one-loop mixings
\begin{equation}
 Q_{duue}\xrightarrow{Y_uY_e}Q_{duq\ell}
                    \xrightarrow{Y_dY_u}Q_{qqq\ell}, \quad 
 Q_{duue}\xrightarrow{Y_dY_u}Q_{qque}
                    \xrightarrow{Y_uY_e}Q_{qqq\ell}\,,
\label{eq:tworoutes}
\end{equation}
or via direct two-loop mixing~\cite{Alonso2014BNVRGE,Banik2026BNVRGE}. The two Higgs contractions are illustrated in \cref{fig:pheno-Higgs}. The resulting kaon coefficient is
\begin{equation}
 C_K^{[3]} \simeq
 -\mathcal{R}_{\rm QCD}C_{[3]}(\Lambda_3)\,\frac{6L^2+L}{(16\pi^2)^2}y_t^2y_by_\tau\,V_{ub}^*V_{td}V_{ts}\,.
 \label{eq:aligned-r-kaon3}
\end{equation}
As for $\mathrm{SU}(2)_L^{[3]}$, the pion coefficient carries an extra $V_{td}/V_{ts}$ suppression at leading order, and so the strongest bound comes from the $p\to K^+\bar\nu$ channel~\cite{Abe2014ProtonKaon,Beneito:2025fzf}.

If $\nu_{iR}^\prime$ overlaps with a light, invisible mass eigenstate $N$, then the operator $Q_{uddN}$ will also contribute to this decay. 
For the case of gauged $\mathrm{SU}(2)_R^{[3]}$ symmetry, and assuming no RH flavour rotation, the leading effect arises via two consecutive one-loop mixings: first, $Q_{uddN}\to Q_{qqdN}$ generates $(u_Ld_L)(b_RN)$; then, the rotation that re-diagonalizes the down-quark Yukawa matrix at $\mu_{\rm EW}$ induces a small $b_R$--$s_R$ rotation \cite{Gisbert:2024sjw,Aebischer:2020lsx}. The combination of these two effects generates $p\to K^+\bar N$ at double-logarithmic order \cite{Helo:2018bgb,Li:2025slp}, which, for a sizeable neutrino mixing, can compete with $p\to K^+\bar\nu_\tau$ in the inclusive kaon search.


Finally, we briefly comment on the effect of right-handed flavour rotations. At the scale $\Lambda_3$ we write $f'_R=\sum_f r_f^{f'}\,f_R$, where $f'_R$ is a gauge eigenstate and the sum over $f$ runs over all mass eigenstates. For example,
$b'_R=r_d^{b'}d_R+r_s^{b'}s_R+r_b^{b'}b_R$. We denote the overlap of $\nu'_{iR}$ with the light state $N$ by $r_N^{\nu_i'}$.
In the case of $\mathrm{SU}(2)_R^{[3]}$, RH rotations\footnote{Products of RH rotation for charged-leptons are also constrained by lepton flavour violating processes (see e.g.~\cite{Isidori:2025rci,Masiero:2026qon}). In particular, $\mu\to e$ conversion in
nuclei~\cite{SINDRUMII:2006dvw} and $\tau\to 3e$~\cite{Belle-II:2025urb} constrain $|r_e^{\tau^\prime} r_\mu^{\tau^\prime}|$ and $|r_e^{\tau^\prime} r_\tau^{\tau^\prime}|$, respectively. For $r_\mu^{\tau^\prime}=0$, the tree-level $Z_R$ contribution to $\mu\to e$ conversion vanishes, while current bounds on $\tau\to 3e$ still allow electron rotations large enough for $p\to\pi^0e^+$ to become the dominant channel for suitable RH quark rotations.} generate $p\to\pi^0\ell^+$ and $p\to K^0\ell^+$ at tree level, with amplitudes proportional to $\left(r_u^{t^{\prime}}\right)^2 r_d^{b^{\prime}} r_{\ell}^{\tau^{\prime}}$ and $\left(r_u^{t^{\prime}}\right)^2 r_s^{b^{\prime}} r_{\ell}^{\tau^{\prime}}$, respectively, where $\ell=e,\mu$. They also allow $p\to K^+\bar\nu_\tau$ through the one-loop mixing $Q_{duue}\to Q_{duq\ell}$~\cite{Alonso2014BNVRGE}, which, 
for very small RH rotations, needs to be compared to the two-loop kaon amplitude in \cref{eq:aligned-r-kaon3}.
These contributions can interfere destructively in the proton amplitude, while interfering constructively in the neutron amplitude, implying that $n\to K^0\bar\nu$ can provide the strongest constraint depending on the rotations.
A single $u_R$ projection also allows the charged-lepton channels through the one-loop mixing $Q_{duue}\to Q_{qque}$~\cite{Alonso2014BNVRGE}. Keeping the dominant top and bottom Yukawa contribution, this would give
\begin{equation}
 C^{LR}_{uju\ell} \simeq -\mathcal R_{\rm QCD}C_{[3]}(\Lambda_3)y_ty_b
r_u^{t^{\prime}} r_{\ell}^{\tau^{\prime}} r_t^{t^{\prime}} r_b^{b^{\prime}} V_{ub}^*V_{tj}
  \frac{3L}{16\pi^2}\,,
 \qquad j=d,s\,.
 \label{eq:rh-charged-oneloop}
\end{equation}
Since this expression is linear in $r_u^{t^{\prime}}$, it can dominate over the corresponding tree-level amplitude for sufficiently small RH rotations, and survives even for $r_d^{b^{\prime}}=r_s^{b^{\prime}}=0$.
Finally, in the presence of a light $N$, RH rotations can also induce at one loop $p\to K^+\bar N$, via
\begin{equation}
    C^{LR}_{udsN} \simeq \mathcal R_{\rm QCD}C_{[3]}(\Lambda_3)y_ty_b\,r_t^{t^\prime} r_b^{b^\prime} r_N^{\nu_3^\prime} V_{ub}^*V_{td}r_s^{b^\prime}\frac{3L}{16\pi^2}\,,
\end{equation}
and similarly for $ C^{LR}_{usdN}$ with the replacement $V_{td}r_s^{b^\prime} \to V_{ts}r_d^{b^\prime}$.

The upshot is that RH flavour rotations can therefore change the dominant decay channel and potentially strengthen the bounds considerably, but their magnitudes are more model-dependent as they are not fixed by the CKM matrix. For the constraints presented in Fig.~\ref{fig:pheno_lowscale} (right panel) and discussed in \cref{sec:discussion}, we thus consider the more conservative scenario with vanishing RH flavour rotations at $\Lambda_3$ and heavy RH neutrinos, for which the leading contribution arises from the two-loop mixing in \cref{eq:aligned-r-kaon3}.

\subsubsection{\texorpdfstring{$\mathrm{SU}(2)_L^{[12]}$}{SU(2)L[12]} instantons}
\label{subsubsec:instantons12}

Before moving onto the high scale $\Lambda_{12}$ dynamics, we briefly comment on the instantons coming from the $\mathrm{SU}(2)_L^{[12]}$ symmetry factor that appears in \cref{eq:su2l-low-breaking}. Since each light family supplies three quark zero modes and one lepton zero mode, a unit-charge instanton in this case generates dimension {\em twelve} operators $\sim q^6\ell^2$, with $\Delta B=\Delta L=\pm2$. These can mediate dinucleon decay~\cite{Morrissey:2005uza}. For $\mathrm{SU}(2)_L^{[12]}$ specifically, the leading mode induces $pn\to\ell^+\bar\nu$, with a $|V_{cd}|^3$ ($|V_{us}|^3$) suppression factor in the case of up- (down-) alignment, while the purely leptonic $pp$ and $nn$ modes require additional interactions, for instance $W$ exchange, to change the quark and lepton content of the operator.

The amplitude of the $\mathrm{SU}(2)_L^{[12]}$ instanton is much smaller than those amplitudes coming from single-family gauge groups that we discussed so far. 
This is due to the presence of four additional zero modes, which supply a factor $(2\pi)^4\rho^6$ in the integral in \cref{eq:instantonWC}. At fixed $g(\Lambda_3)$ and $M_j/\Lambda_3$, their Wilson coefficient thus scales as $\Lambda_3^{-8}$ with the same tunnelling factor $e^{-8\pi^2/g^2(\Lambda_3)}$ as in the single-family case. At the hadronic scale, the light-quark operators match onto dinucleon operators: the six-quark
matrix elements introduce a factor of order $\Lambda_{\rm had}^6$~\cite{He:2021mrt}, and the resulting coefficients scale as $\Lambda_3^{-2}(\Lambda_{\rm had}/\Lambda_3)^6$, up to instanton and flavour factors. Given this strong power suppression, we expect the $\Delta B = \pm 2$ observables to provide comparatively very weak constraints, and so we neglect them in our analysis.


\subsection{High scale phenomenology (\texorpdfstring{$\Lambda_{12}$}{Lambda 12})} 
\label{sec:Lambda12}

We now turn to the high scale symmetry breaking step.
We consider models in which the gauge symmetries acting on the light families, namely $\mathrm{SU}(2)_L^{[12]}$ and $\mathrm{U}(1)_X$ in the LH and RH scenarios, originate from a fully deconstructed product of gauge factors. More precisely, we consider the following two breaking
patterns in the LH and RH scenarios, respectively,
\begin{align}
& \mathrm{SU}(2)_L^{[1]}\times\mathrm{SU}(2)_L^{[2]}
 \xrightarrow{\Lambda_{12}}\mathrm{SU}(2)_L^{[12]}\,, \label{eq:L1L2} \\
 & \mathrm{SU}(2)_R^{[1]}\times\mathrm{SU}(2)_R^{[2]} \times \mathrm{U}(1)_{B-L}
 \xrightarrow{\Lambda_{12}}\mathrm{U}(1)_X. \label{eq:R1R2}
\end{align}
Such a breaking step can explain the hierarchies between the first two generations (in both quarks and leptons), and generate the Cabibbo mixing. See {\em e.g.}~\cite{Bordone:2017bld,Davighi:2023iks} and many other references therein. The typical scale of this symmetry breaking transition should be of order
\begin{equation}
    \Lambda_{12} \sim 500 \text{~TeV},
\end{equation}
possibly somewhat higher or lower depending on the particularities of the model. The main reason why this scale ought to be so high is the constraints coming from kaon mixing ({\em e.g.} the $\epsilon_K$ observable).

Both third-family groups are spectators at this step, and their subsequent breakings at $\Lambda_3$ are still assumed to be as given in \cref{eq:su2l-low-breaking,eq:su2r-low-breaking}. We focus now on the instanton phenomenology of each light site, which generates a dimension-six operator containing three quark fields of family $i$, one per colour, and one lepton field of the same family.

Between scales $\Lambda_{12}$ and $\Lambda_3$, we keep only gauge running effects, which are universal in the light families and therefore preserve the flavour structure of each instanton operator. We neglect flavour mixing from the interactions that generate the light-family Yukawa couplings in this interval.\footnote{We assume that, among the deconstructed $\mathrm{SU}(2)$ factors, the Higgs sector is charged only under the third-family group and that the light-family Yukawa couplings arise through higher-dimensional operators, as is usually the case in flavour deconstructed models. If the light families couple to active VLFs above $\Lambda_3$, additional flavour conversion in this interval can exist and is model dependent. These effects typically have a small impact on the phenomenology of $SU(2)_R^{[1]}$, which is dominated by $p\to\pi^0 e^+$ at tree level as we will see, while they can be relevant for $SU(2)_R^{[2]}$ depending on their magnitudes.} 
In the RH scenario, the light fermions carry their SM hypercharges under $\mathrm{U}(1)_X$, and we denote by $C_{[i]}$ the coefficient of the charged component of the instanton operator. Since the three quark flavour indices coincide, the gauge evolution is multiplicative and given by~\cite{Alonso2014BNVRGE,Aebischer:2026zxv}
\begin{equation}
16 \pi^2 \frac{d C_{[i]}}{d \ln \mu}=-C_{[i]} \begin{cases}4 g_s^2+15 g_{L, 12}^2+\frac{1}{3} g_Y^2 & \mathrm{LH}, \\ 4 g_s^2+\frac{26}{3} g_X^2 & \mathrm{RH} .\end{cases}
\end{equation}
For a dynamical RH neutrino, the neutral component of the RH instanton operator evolves independently, with $\frac{26}{3}g_X^2$ replaced by $2g_X^2$. At the lower threshold scale $\Lambda_3$, before flavour rotations, the LH operator matches onto $C^{qqq\ell}_{iiii}=-C_{[i]}$, while the charged component of the RH operator matches onto $C^{duue}_{iiii}=-C_{[i]}$.
\subsubsection{Breaking \texorpdfstring{${\rm U}(2)_q$}{U(2)q}}
\label{subsubsec:breaking-u2q}
For the LH scenario, where the dynamics explicitly breaks the ${\rm U}(2)_q$ flavour symmetry,
we impose the up- or down-alignment condition at the scale $\Lambda_3$, consistently with our treatment of the RG running between $\Lambda_{12}$ and $\Lambda_3$. Of course, this implies some amount of misalignment at the high matching scale, but this is a higher-order effect that we can safely neglect.

For an $\mathrm{SU}(2)_L^{[1]}$ gauge symmetry, the strongest bound in either exact alignment scenario comes from the 
\begin{equation}
    p \to \pi^0 e^+
\end{equation} 
decay~\cite{SK2020PionLeptons}, since the charged component of the instanton operator already contains a piece $(u_Ld_L)(u_Le_L)$ at tree level, accompanied by a CKM factor $V_{ud}$ in the up-alignment scenario, or a factor $(V_{ud}^*)^2$ for down-alignment.

For an $\mathrm{SU}(2)_L^{[2]}$ factor, the leading channel depends on the alignment assumption. For down-alignment, each $c'_L$ has a $u_L$ component entering with $V_{us}^*$. The charged component gives $p\to K^0\mu^+$ at tree level with $(V_{us}^*)^2$, which sets the strongest bound~\cite{SK2022MuonKaon}. The neutral term contains two strange quarks, and cannot mediate nucleon decay at tree level. For up-alignment, the neutral term contains one charm, while the charged term contains two. A single radiative
$c_L\to u_L$ conversion therefore suffices for $p\to K^+\bar\nu_\mu$. Keeping only the SMEFT contribution, the coefficient for either ordering of the down quarks is
\begin{equation}
 \left. C_K^{[2]} \right|_{\rm SMEFT}\simeq
 \mathcal R_{\rm QCD}\,C_{[2]}(\Lambda_3)\,
 \frac{2L}{16\pi^2}(X_d)_{cu}V_{cd}V_{cs}\,.
\end{equation}
The hierarchy $m_c\ll m_W$ gives rise to additional logarithmically enhanced contributions from SM charged-current interactions below the EW scale. In this case, a single $W$ exchange between the charm and either down-type quark in the neutral operator is enough to induce the requisite flavour structure. Although this double-insertion is formally of dimension eight in LEFT power counting, it carries the same Yukawa and CKM suppression as the SMEFT contribution and can therefore be numerically dominant.  At leading logarithmic order, these are given by
\begin{equation}
 C_K^{[2]}\simeq
 \mathcal R_{\rm QCD} C_{[2]}(\Lambda_3)
 \frac{V_{cd}V_{cs}}{16\pi^2}
 \left[
 2(X_d)_{cu}L
 +
 6\sum_{j=d,s,b}
 V_{cj}V_{uj}^*y_j^2\,\ln\left(\frac{m_W^2}{\max(m_c^2,m_j^2)}\right)
 \right]\,,
 \label{eq:aligned-l2-kaon}
\end{equation}
where the second term is the SM charged-current contribution. For $\Lambda_3=10\,\mathrm{TeV}$, the weak contribution dominates, enhancing the amplitude by approximately a factor of six compared to SMEFT running alone.\footnote{\label{fn:virtual-charm-LH} An SM charged-current interaction can also contract the virtual $c_L$ directly. The leading contribution in the heavy-charm expansion scales as $G_F/m_c^2$, and generates dimension-ten operators containing five quarks, one neutrino and a derivative. We neglect this contribution, whose evaluation would require additional hadronic matrix elements unknown to us. For a related calculation involving a virtual right-handed bottom quark, see Ref.~\cite{Beneke:2024hox}.}

In this scenario, the inclusive $p\to K^+\bar\nu$ search gives the strongest  bound~\cite{Alonso2014BNVRGE,Gisbert:2024sjw,Abe2014ProtonKaon}, the pion channel being again CKM-suppressed. If the two quark sectors share the Cabibbo rotation, both kaon channels can arise at tree level, with amplitudes proportional to $(U_u)_{2u}^2(U_d)_{2s}$ and $(U_u)_{2u}(U_d)_{2d}(U_d)_{2s}$, for the charged and neutral channels, respectively. We summarise the leading decay channels for the three single-family $\mathrm{SU}(2)_L$ sites in \cref{tab:su2l-leading}.

\begin{table}[t]
\centering
\small
\setlength{\tabcolsep}{4pt}
\renewcommand{\arraystretch}{1.18}
\begin{tabular}{@{}lccc@{}}
\hline
LH alignment & $\mathrm{SU}(2)_L^{[1]}$
             & $\mathrm{SU}(2)_L^{[2]}$
             & $\mathrm{SU}(2)_L^{[3]}$ \\
\hline
Up   & $p\to\pi^0e^+$ (0L)
     & $p\to K^+\bar\nu_\mu$ (1L)
     & $p\to K^+\bar\nu_\tau$ (1L) \\
Down & $p\to\pi^0e^+$ (0L)
     & $p\to K^0\mu^+$ (0L)
     & $p\to K^+\bar\nu_\tau$ (2L) \\
\hline
\end{tabular}
\caption{Most constraining channel for each $\mathrm{SU}(2)_L$ site separately. In parentheses we give the loop order at which the process arises, with 0L denoting a tree level contribution. Up and down alignment correspond to $U_u=\mathbf{1}$ and $U_d=\mathbf{1}$ at $\Lambda_3$, respectively, see \cref{eq:su2l-alignments}.}
\label{tab:su2l-leading}
\end{table}

\subsubsection{Breaking \texorpdfstring{${\rm U}(2)_{u,d}$}{U(2)u,d}}


We now turn to the ${\rm U}(2)$-breaking dynamics in the right-handed quark sector, assuming the symmetry breaking pattern~\eqref{eq:R1R2}.
We first discuss the relevant phenomenology of each instanton site assuming that the RH flavour rotations are absent and that the RH neutrinos are too heavy for nucleon decay. We will comment on these two aspects towards the end of the discussion and eventually relax the assumptions, allowing for RH rotations (in both quarks and leptons) as well as a light RH neutrino. We neglect mixing between the RH neutrinos and the SM neutrinos, while allowing for mixing amongst the RH neutrinos themselves.

As was the case for the left-handed first site, the  $p\to\pi^0e^+$ channel gives the strongest bound for a gauged $\mathrm{SU}(2)_R^{[1]}$ factor, now due to the operator $C^{RR}_{udue}(\mu_{\rm had})=\mathcal R_{\rm QCD}C_{[1]}(\Lambda_3)$. 
For gauged $\mathrm{SU}(2)_R^{[2]}$, the charged component of the instanton operator contains two charm fields, and the first operators with three light quarks only arise again via two consecutive one-loop mixings or via direct two-loop
mixing~\cite{Alonso2014BNVRGE,Banik2026BNVRGE}, exactly as in \cref{eq:tworoutes,eq:aligned-r-kaon3} for $\mathrm{SU}(2)_R^{[3]}$. In this case, however, the suppression from the smaller second-generation Yukawa couplings is partially compensated by larger CKM matrix elements. Keeping only the contributions from SMEFT running, the two flavour structures for the kaon channel satisfy $C^{LL}_{uds\mu}=C^{LL}_{usd\mu}\equiv C_K^{[2]}$ at $\mu_{\rm had}$, with
\begin{equation}
    \left. C_K^{[2]} \right|_{\rm SMEFT} \simeq -\mathcal R_{\rm QCD}C_{[2]}(\Lambda_3)\,
    \,
    y_c^2y_sy_\mu\,V_{us}^{*}V_{cd}V_{cs}\frac{6L^2+L}{(16\pi^2)^2}\,.
    \label{eq:aligned-r2-kaon}
\end{equation}
As for the LH case discussed above, the hierarchy $m_c\ll m_W$ gives rise to additional logarithms from SM charged-current interactions below the EW scale~\cite{Hou:2005iu,Dorsner:2012nq} that are not so small. In particular, two $W$ exchanges can convert $(c_Rs_R)(c_R\mu_R)$ directly into $(u_Ld_L)(s_L\nu_{\mu L})$, with the same Yukawa and CKM suppression as \cref{eq:aligned-r2-kaon}. These additional contributions add to the pure SMEFT running coefficients, giving finally
\begin{equation}
    C_K^{[2]} \simeq -\mathcal R_{\rm QCD}C_{[2]}(\Lambda_3)
    \frac{y_c^2y_sy_\mu\,V_{us}^{*}V_{cd}V_{cs}}{(16\pi^2)^2}\left[\underbrace{6 L^2+L}_{\text {SMEFT }}+\underbrace{24 L \ln \left(m_W^2/m_c^2\right)}_{\text {mixed } H W}+\underbrace{24 \ln^2 \left(m_W^2/m_c^2\right)}_{\text {pure } W W}\right]\,.
    \label{eq:aligned-r2-kaonfull}
\end{equation}
We find again that, for $\Lambda_3=10\,\mathrm{TeV}$, the contribution from two $W$ exchanges dominates, enhancing the total amplitude by more than an order of magnitude compared to the SMEFT running alone.\footnote{Analogously to the LH case discussed in \cref{fn:virtual-charm-LH}, one can contract the remaining $c_R$ in the one-loop generated $Q_{qque}$ with the SM charged-current operator $(\bar c_L\gamma^\rho s_L)(\bar d_L\gamma_\rho u_L)$. Here, the opposite chiralities of the charm fields allow
a mass insertion in the charm propagator, generating a dimension-nine operator proportional to $G_F/m_c$ and mediating $p\to K^0\mu^+$, or $p\to\pi^0\mu^+$ upon replacing $s_L$ with $d_L$. This contribution avoids the second Higgs loop and the associated $y_\mu$ suppression. We again neglect this contribution, which would require the knowledge of the five-quark hadronic matrix elements.}
The pion coefficient $C^{LL}_{udd\mu}$ follows by replacing $V_{cs}$ with $V_{cd}$, giving a $p\to\pi^+\bar\nu_\mu$ rate which is again subleading compared to $p\to K^+\bar\nu$.

For a light right-handed neutrino $N$, instantons of $\mathrm{SU}(2)_R^{[1]}$ would induce $p\to\pi^+\bar N$ and $n\to\pi^0\bar N$ decays at tree level, provided that $N$ is sufficiently light for these decays to happen. Of these two modes, the neutron search is stronger~\cite{Jung2026NeutrinoPion}, but $p\to\pi^0e^+$ still sets the strongest bound on $C_{[1]}$. For $\mathrm{SU}(2)_R^{[2]}$, $Q_{uddN}\to Q_{qqdN}$ generates $(u_Ld_L)(s_RN)$ already at one loop, which gives the leading contribution from this site to the inclusive kaon search via $p\to K^+\bar N$ already for $|r_N^{\nu_2^\prime}|\gtrsim10^{-6}$~\cite{Alonso2014BNVRGE,Abe2014ProtonKaon}.

Finally, we comment on the effect of right-handed flavour rotations. For small RH quark rotations, $p\to\pi^0e^+$ remains the most constraining channel for $\mathrm{SU}(2)_R^{[1]}$. For $\mathrm{SU}(2)_R^{[2]}$, the tree-level $p\to K^0\mu^+$ amplitude scales as $(r_u^{c^\prime})^2$, since both charm fields must project onto $u_R$. At one loop, a single projection suffices to generate both $p\to K^0\mu^+$ and $p\to K^+\bar\nu_\mu$ through the mixings $Q_{duue}\to Q_{qque}$ and $Q_{duue}\to Q_{duq\ell}$, respectively. The former contribution follows from \cref{eq:rh-charged-oneloop} with $(t,b)\to(c,s)$ and $L\to L+2\ln(m_W^2/m_c^2)$ to account for the additional weak logarithm. 

For a sufficiently light $N$, the neutral instanton vertex also generates $p\to K^+\bar N$ at tree level on both sites $[2]$ and $[3]$, with coefficients proportional to $r_u^{c'} r_d^{s'} r_s^{s'} r_N^{\nu_2'}$ and $r_u^{t'} r_d^{b'} r_s^{b'} r_N^{\nu_3'}$ at scale $\Lambda_3$, respectively.
The relative strength of the charged-lepton and invisible kaon bounds thus depends on the RH quark rotations and the overlap $r_N^{\nu_i^\prime}$ \cite{SK2022MuonKaon,Abe2014ProtonKaon}.\footnote{With RH $d$--$s$ mixing, the decays $\Lambda_c^+\to\pi^+\bar N$ and $\Lambda_c^+\to K^+\bar N$ can remain kinematically accessible even when $N$ is too heavy for nucleon decay. In the scenarios considered here, we expect the stronger bound on $C_{[2]}$ to come from $p\to K^+\bar\nu_\mu$, which is independent of $m_N$, see \cref{eq:aligned-r2-kaonfull}.}

\Cref{tab:su2r-leading} summarises the leading decay channels for the RH scenario. When tree-level amplitudes dominate, the hierarchy of bounds depends on the relative sizes of the RH flavour rotations. For heavy $\nu_R$, $p\to\pi^0\mu^+$ gives a stronger bound than $p\to K^0\mu^+$ on site $[2]$ for $|r_d^{s^\prime}/r_s^{s^\prime}|\gtrsim0.14$, and than $p\to\pi^0e^+$ on site $[3]$ for $|r_\mu^{\tau^\prime}/r_e^{\tau^\prime}|\gtrsim1.2$. For a light $N$ on site $[3]$, the neutron channel $n\to\pi^0\bar N$ becomes more constraining than $p\to K^+\bar N$ for $|r_s^{b^\prime}/r_d^{b^\prime}|\lesssim0.55$.\footnote{This estimate assumes $m_N\simeq0$. In the mass range $m_p-m_{K^+}<m_N<m_n-m_{\pi^0}$, approximately $445$--$805\,\mathrm{MeV}$, the kaon channel is kinematically forbidden, while the neutron channel remains accessible provided an $uddN$ operator is generated. A detailed analysis of this regime would require taking into account the mass dependence of both the decay rates and the experimental efficiencies~\cite{Li:2025slp}.}
Near RH alignment, the loop-induced kaon channels can again provide the strongest bounds on sites $[2]$ and $[3]$.

\begin{table}[t]
\centering
\small
\setlength{\tabcolsep}{2pt}
\renewcommand{\arraystretch}{1.57}
\begin{tabular*}{\linewidth}{@{\extracolsep{\fill}}ccccc@{}}
\toprule
RH rotation & $\nu_R$ & $\mathrm{SU}(2)_R^{[1]}$
                       & $\mathrm{SU}(2)_R^{[2]}$
                       & $\mathrm{SU}(2)_R^{[3]}$ \\
\midrule
\multirow{2}{*}{No mixing}
 & Heavy & $p\to\pi^0e^+$ (0L)
         & $p\to K^+\bar\nu_\mu$ (2L)
         & $p\to K^+\bar\nu_\tau$ (2L) \\
 & Light & $p\to\pi^0e^+$ (0L)
         & $p\to K^+\bar N$ (1L)
         & $p\to K^+ + \mathrm{inv.}$ (2L) \\
\midrule
\multirow{2}{*}{Generic mixing}
 & Heavy & $p\to\pi^0e^+$ (0L)
         & $p\to K^0\mu^+$ (0L)
         & $p\to\pi^0e^+$ (0L) \\
 & Light & $p\to\pi^0e^+$ (0L)
         & $p\to K^+\bar N$ (0L)
         & $p\to K^+\bar N$ (0L) \\
\bottomrule
\end{tabular*}
\caption{Most constraining channel for each $\mathrm{SU}(2)_R$ site separately.
In parentheses we give the loop order at which the process arises, with 0L denoting a tree level contribution.
We consider scenarios with or without a light right-handed neutrino, and scenarios with or without right-handed flavour rotations. The scenario with RH rotations is chosen to be close to the bounds from flavour and $\mu \to e$ conversion.
For light $N$ we take $m_N\simeq0$ and $|r_N^{\nu_i^\prime}|=1$ for the site considered.}
\label{tab:su2r-leading}
\end{table}


\subsection{Deeper in the UV: reunification? (\texorpdfstring{$\Lambda_{\rm Sp}$}{Lambda Sp})}
\label{sec:unification}

We close our analysis by considering a possible UV re-unification\footnote{In UV completions where hypercharge emerges from a semisimple gauge group, magnetic monopole production can impose additional cosmological
constraints on models of flavour deconstruction~\cite{Pesut:2026fyl}. The breaking $\mathrm{Sp}(4)\to\mathrm{SU}(2)\times\mathrm{SU}(2)$
considered here does not itself produce topologically stable monopoles.} of the two light-family gauge groups via a symplectic symmetry group~\cite{Davighi:2022fer,Davighi:2022bqf,Gosnay:2026dye},
\begin{equation}
    \mathrm{Sp}(4)_X^{[12]}
    \xrightarrow{\Lambda_{\rm Sp}}
    \mathrm{SU}(2)_X^{[1]}\times
    \mathrm{SU}(2)_X^{[2]}\,,
    \qquad X=L,R\,,
\end{equation}
which implies a matching condition on the gauge couplings, 
\begin{equation} \label{eq:g1g2}
    g_1(\Lambda_{\rm Sp}) = g_2(\Lambda_{\rm Sp})\, .    
\end{equation}
This breaking step is triggered by the vev of a real scalar field transforming in the antisymmetric $\mathbf{5}$ representation of $\mathrm{Sp}(4)_X$. 

In a specific model, this step can generate the first generation Yukawa couplings and the Cabibbo mixing ({\em e.g.} by integrating out heavy Higgs components, following the mechanism of~\cite{Davighi:2022fer}). The natural scale, relative to $\Lambda_{12}$, is therefore set by the SM flavour structure~\cite{Davighi:2023iks}. For instance, a model with ${\rm Sp}(4)_L$ breaking only might suggest 
    $\Lambda_{\rm Sp} \sim \frac{1}{\lambda} \Lambda_{12}$  
where $\lambda \sim 0.2$ is the Cabibbo angle, while a model with ${\rm Sp}(4)_R$ breaking only might suggest $\Lambda_{\rm Sp} \sim \frac{y_2}{y_1} \Lambda_{12}$ which is considerably larger.
This spread of scales is very roughly indicated in Fig.~\ref{fig:symmetry-breaking} by considering scale separations $\Lambda_{\rm Sp} \sim (5 \div 50) \Lambda_{12}$,
and we take this to inform our benchmark values for the scale separation when making the plots in Fig.~\ref{fig:pheno_highscale}. Note that if this scale separation is made larger, the relative importance of the ${\rm Sp}(4)$ instantons will only decrease -- as we shall now show, they are already subleading compared to the ${\rm SU}(2)_X^{[1]}$ instantons already discussed.

The $\mathrm{Sp}(4)_X$ instantons generate dimension-six
baryon-number-violating operators~\cite{Csaki:1998vv,Csaki:2019vte}, whose WCs we compute in Appendix~\ref{app:sp4}.
For our analysis, we assume that any VLFs that may be responsible for generating the light-family Yukawa couplings decouple, and we comment on their inclusion in \cref{sec:discussion}. A realistic model will also typically need further BSM scalars coupled to the ${\rm Sp}(4)_X$ symmetries. We here consider a minimal scalar sector that realises the chain of symmetry-breaking steps and allows the light families to couple to the Higgs via higher-dimensional operators, as follows.
In both scenarios, the two light sites are connected by a real bidoublet originating from a second real $\mathbf{5}$ of $\mathrm{Sp}(4)_X^{[12]}$. In the LH scenario, an additional real $(\mathbf{4},\mathbf{2})$ of $\mathrm{Sp}(4)_L^{[12]}\times\mathrm{SU}(2)_L^{[3]}$ provides the link to the third family, with only one bidoublet remaining light below $\Lambda_{12}$. In the RH scenario, a complex $\mathbf{4}$ of $\mathrm{Sp}(4)_R^{[12]}$ with $B-L=1$ provides the two scalar doublets responsible for the breaking to $\mathrm{U}(1)_X$. These choices yield $(N_f,N_s,N_{\mathrm{VLF}})=(4,2,0)$
on each site in both scenarios. Note that it will be important for our phenomenological analysis to set out an explicit field content for these models, because it determines the running of the gauge couplings -- to which the instanton amplitudes are exponentially sensitive.

For both $\mathrm{Sp}(4)_L$ and $\mathrm{Sp}(4)_R$ instantons, the strongest constraint from nucleon decay at leading order in flavour rotations comes from their contribution to the $p\to\pi^0e^+$ decay, which is mediated at tree level by the first-family operator $(ud)(ue)$ whose coefficient we derive in \cref{eq:sp4-family-ops} in the Appendix. 
We evaluate the direct $\mathrm{Sp}(4)$ contribution using \cref{eq:sp4WCapprox} for $\rho<1/\Lambda_{\rm Sp}$, which we can compare directly to the $\mathrm{SU}(2)_X^{[1]}$ instanton contribution to the same process using \cref{eq:instantonWC}, evaluated for $1/\Lambda_{\rm Sp} < \rho < 1/\Lambda_{12}$. For the benchmark setup that we will introduce in \S \ref{sec:discussion}, we take representative values $\Lambda_{12}=1000\,\mathrm{TeV}$ and $v_{\mathbf{5}}=\Lambda_{\rm Sp}=5\Lambda_{12}$ for the two scales of relevance, and we keep only
the $\mathrm{Sp}(4)$-breaking vev in the small-instanton action.
In performing this calculation, we find that the direct $\mathrm{Sp}(4)$ contribution to the $p\to\pi^0e^+$ amplitude is at most at the percent level relative to the contribution coming from the $\mathrm{SU}(2)_X^{[1]}$ instanton. The inclusion of the ${\rm Sp}(4)$ instanton thus has a negligible impact on the exclusion contours, and so we drop it in making the plots shown in Fig.~\ref{fig:pheno_highscale}.

To complete our analysis, we note that the flavour-off-diagonal Wilson coefficient $C_{12}$, defined in \cref{eq:sp4-family-matrix} of the Appendix, also mediates $p\to K^+\bar\nu_\mu$ at tree level in the LH scenario and, for a sufficiently light $N$ overlapping with $\nu_{2R}$, $p\to K^+\bar N$ in the RH scenario, even in exact RH flavour alignment. These contributions can exceed those of $\mathrm{SU}(2)_X^{[2]}$ to the corresponding channels, but give weaker constraints than $p\to\pi^0e^+$ from $\mathrm{SU}(2)_X^{[1]}$.

The main phenomenological consequence of a UV ${\rm Sp}(4)_X$ reunification step is therefore not any direct ${\rm Sp}(4)$ instanton contribution, but rather the gauge matching condition~\eqref{eq:g1g2}. Recall that, due to the exponential sensitivity of instanton amplitudes to gauge couplings, such a constraint has a very important effect in tying the $SU(2)_X^{[2]}$-induced amplitudes to those from $SU(2)_X^{[1]}$.
Since the two light sites have identical one-loop beta functions,
this equality is preserved down to $\Lambda_{12}$, up to non-universal threshold corrections. Consequently, the second site inherits the stringent bound on $g_1$ from $p\to\pi^0e^+$ mediated by the instantons of the first site. Through the matching conditions at $\Lambda_{12}$, this bound translates into an upper limit on $g_{L,12}$ in the LH scenario and on $g_X$ at fixed $g_{B-L}$ in the RH scenario, giving rise to strong proton decay exclusion bands that we will illustrate in Fig.~\ref{fig:pheno_highscale}.

\section{Results and Discussion} \label{sec:discussion}

We are now ready to put things together, and show the constraints on our multi-scale flavour deconstruction scenarios coming from proton decay.

\subsection{Complementarity with low scale gauge boson phenomenology}
\label{sec:lowscalepheno}


We have shown how gauged ${\rm SU}(2)_{L,R}^{[3]}$ factors, which are linearly realised near the TeV scale in flavour deconstruction models, give rise to proton decay via instanton effects. In order to appreciate the importance of these bounds, we must compare them with the other leading constraints on these models~\cite{Allwicher:2025bub}.
More details are given in Appendix~\ref{app:pheno}.

For the low scale symmetry breaking step ($\Lambda_3$), the relevant consequences of the model are almost entirely fixed by the symmetry breaking pattern. For the LH scenario, the breaking~\eqref{eq:su2l-low-breaking} gives an ${\rm SU}(2)_L$ triplet of heavy vector gauge bosons, with mass
\begin{equation}
    M_L = v_L \sqrt{g_{L,12}^2 + g_{L,3}^2} 
\end{equation}
We can take as independent parameters the mass $M_L$ and the gauge mixing angle parameter $\tan\theta := g_{L,12}/g_{L,3}$, where $g_L$ is the SM value of the $SU(2)_L$ gauge coupling evaluated at the matching scale.
For the RH scenario, the breaking~\eqref{eq:su2r-low-breaking} gives a neutral $Z^\prime$ boson plus a right-handed charged $W^{\prime \pm}$ pair, with masses:
\begin{equation}
    M_{Z_R} = \frac{v_X}{2} \sqrt{g_X^2+g_{R,3}^2}:=M_R, \qquad M_{W_R}=\frac{g_{R, 3} v_X}{2} = M_R \cos\theta\, ,
\end{equation}
where similar to before we define the gauge mixing angle via $\tan\theta=g_X/g_{R,3}$. In both scenarios,
this determines all the couplings of the heavy gauge bosons in terms of the pair of parameters $(M_X, \theta)$, up to an assumption regarding fermion flavour alignment: here, we assume down-alignment in the LH scenario, and the absence of RH rotations in the RH scenario. As discussed in \cref{sec:su2l3,sec:su2r3}, these choices give a conservative estimate of the bounds, since more general flavour rotations can induce contributions already at tree level or one loop.

For the gauge bosons predicted by the TeV scale breaking steps~\eqref{eq:su2l-low-breaking} and~\eqref{eq:su2r-low-breaking}, the leading experimental constraints come from EWPOs and high mass Drell--Yan searches at the LHC in di-lepton final states (both $\ell\ell$ and $\ell\nu$, in general). There are also competitive constraints coming from flavour observables, with the $B_s \to \mu^+ \mu^-$ branching ratio being especially sensitive for deconstructed ${\rm SU}(2)_L$ and $B \to X_s \gamma$ the most important for the right-handed version. However, these flavour bounds have been shown to be subleading compared to the EWPOs and Drell--Yan data~\cite{Davighi:2023xqn,Davighi:2023evx,Davighi:2025cqx,deBlas:2025gyz}, independent of our assumptions regarding the degree of up- or down-alignment. 

\begin{figure}
    \centering
    \includegraphics[width=0.48\linewidth]{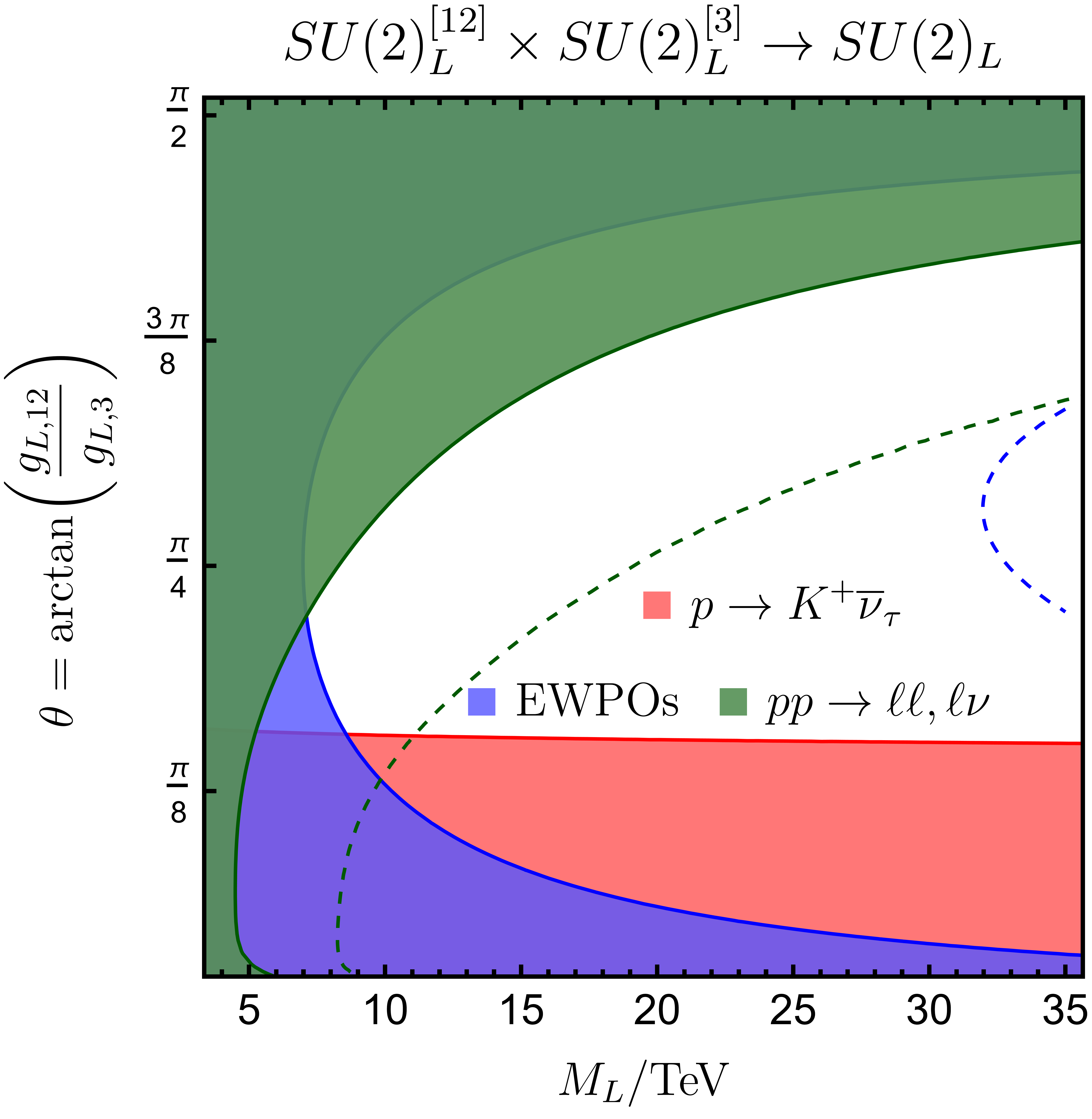}
    \hfill
    \includegraphics[width=0.48\linewidth]{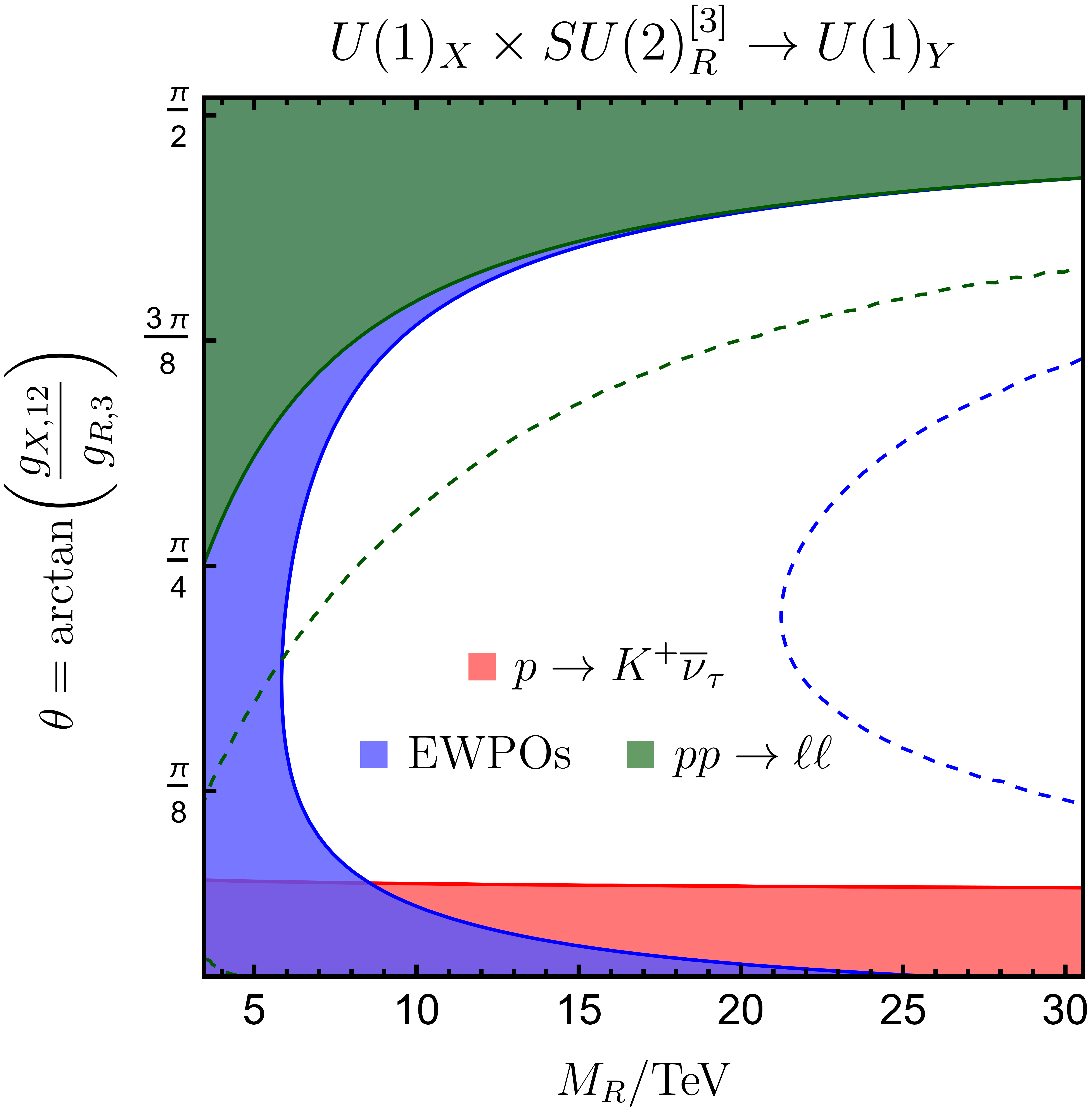}
    \caption{Leading bounds on the low-energy scenarios predicted by electroweak flavour deconstruction models, shown in comparison to the bounds from instanton-induced proton decay $p \to K^+ \bar\nu$ (red) computed in this work. We show constraints from a fit to electroweak precision observables (blue) together with future projections from FCC-ee in dashed blue, as well as LHC constraints from the $pp \to \ell^+\ell^-$ Drell--Yan process, for all $\ell \in \{e, \mu, \tau\}$ and $pp \to \ell \nu$ where appropriate (green), with HL-LHC projections shown in dashed green. For LH deconstruction, we assume exact down alignment, motivated by the suppression of tree-level contributions to neutral-meson mixing in the down sector. For RH deconstruction, we neglect RH flavour rotations and nucleon decay via heavy right-handed neutrinos. In both scenarios, we assume the minimal fermion content required by the gauge symmetry, with no additional VLFs, and include only the scalars needed to trigger symmetry breaking. }
    \label{fig:pheno_lowscale}
\end{figure}

In Appendix~\ref{app:pheno} we compute the bounds coming from EWPOs and Drell--Yan data, by matching onto the relevant dimension-6 SMEFT operators at tree level. For the EWPOs, we perform a fit following the likelihood set out in Ref.~\cite{Breso-Pla:2021qoe}, while for Drell--Yan we use the \texttt{HighPT} code~\cite{Allwicher:2022gkm,Allwicher:2022mcg}.
These bounds, together with the ones from ${\rm SU}(2)_X^{[3]}$ instanton-induced proton decay in the channel $p \to K^+ \bar\nu$, are shown in \cref{fig:pheno_lowscale}.
We include also future projections for both FCC-ee (for the EWPOs) and HL-LHC (for the $pp \to \ell\ell, \ell\nu$ Drell--Yan).

In the context of these existing bounds, the importance of the instanton-induced proton decay bounds is striking.
The key feature
is that the proton decay bound directly constrains how strongly the new gauge interactions can couple to the third family, essentially putting a direct constraint on $g_{X,3}$ that is only very weakly dependent on the scale $v_X$ (equivalently $M_X$). 
This is because the exponential sensitivity of the proton decay rate to the gauge coupling swamps the power-law dependence on the mass, here $\sim \Lambda_3^{-4}$. In contrast, the other collider bounds all depend via a power-law on {\em both} the coupling and the mass, giving effects that decouple when we go to large mass (modulo passing to a non-perturbative singular point in $\theta$ at which a coupling diverges). 
This is why the proton decay bounds, shown in red in Fig.~\ref{fig:pheno_lowscale}, are approximately horizontal even out to very high masses, making them highly complementary to collider bounds. As the plots clearly show, these Super-K bounds will continue to be highly complementary even with the leap forward in EWPO (Drell--Yan) sensitivity brought by FCC-ee (HL-LHC).
For instance, increasing $M_L$ from $10$ to $100\,\mathrm{TeV}$ relaxes the lower bound on $\theta$ by only a few percent, while the FCC-ee sensitivity starts to drop after 30 TeV or so (this is better illustrated in Fig.~\ref{fig:pheno_highscale}, for which the x-axis range is extended).

This exponential dependence on the gauge coupling also makes these bounds remarkably insensitive to any flavour suppression of the proton decay amplitude. This is illustrated by comparing the two panels of \cref{fig:pheno_lowscale}, which correspond to the LH and RH deconstruction models: despite the very different Yukawa suppressions entering \cref{eq:su2l-third-kaon,eq:aligned-r-kaon3}, the upper bounds on the third-family gauge couplings ({\em i.e.} the lower bounds on the gauge mixing angle $\theta$) end up being comparable, with the stronger lower bound on $\theta$ in the LH scenario following mostly from $g_L>g_Y$.

These bounds are also largely independent of the UV dynamics responsible for the light-family flavour structure. In realistic flavour models, extra VLFs are typically needed to generate the higher-dimensional operators responsible for giving small Yukawas to the light families. These VLFs bring additional zero modes that can further suppress the instanton amplitude via mass insertions, see \cref{eq:instantonWC}. We did not include any VLFs when computing the bounds in \cref{fig:pheno_lowscale}, but we found numerically that their presence would have a negligible impact: for instance, a vector-like quark doublet of mass $\sim \,\mathrm{TeV}$ charged under $\mathrm{SU}(2)_L^{[3]}$ suppresses the proton decay rate by approximately six orders of magnitude, yet relaxes the lower bound on $\theta$ by only $10\%$ at $\Lambda_3 =10$ TeV, owing again to the exponential dependence on the gauge coupling. Furthermore, such light VLFs would themselves be targets of direct searches, while sufficiently heavy fermions decouple (modulo Higgs naturalness issues), and do not bring any additional suppression to the instanton amplitude.

Finally, it is instructive to consider these results from the perspective of the approximate $U(2)^5$ flavour symmetry underlying the main motivation of flavour deconstruction. Both $Q_{qqq\ell}^{3333}$ and $Q_{duue}^{3333}$ are $U(2)^5$ singlets~\cite{Beneito:2025fzf}, and an exact $U(2)^5$ symmetry therefore allows the third-family instanton vertices while protecting the proton by forbidding their communication to light quarks. Nevertheless, the breaking of $U(2)^5$ already required to reproduce the observed fermion masses and CKM mixing is sufficient to induce $p\to K^+\bar\nu_\tau$ at two loops in both scenarios and to provide relevant instanton phenomenology. Moreover, the exact down-alignment adopted in our LH scenario, motivated by the suppression of tree-level contributions to neutral-meson mixing in the down sector, is also a conservative choice, as more general flavour rotations can induce proton decay already at tree level, potentially strengthening the bounds considerably (see \cref{sec:su2l3,sec:su2r3}).

\subsection{Impact of the high scale ${\rm U}(2)$-breaking dynamics}
\label{sec:highscalepheno}

We now consider the further deconstruction of the light families at $\Lambda_{12} \sim$ few 100 TeV, which recall generates the mass hierarchies within the first two generations. Unlike the $\Lambda_3$ layer, the gauge bosons generated by this breaking are not constrained at all by direct LHC searches or EWPOs; rather, they must sit at such a high scale so as to not contravene the bound coming from the most sensitive flavour observable. Depending on the alignment assumption, this will be $K$- or $D$-meson mixing observable. We have chosen a benchmark scale of $\Lambda_{12}=1000$ TeV in order to be well safe from this bound (for deconstructed ${\rm SU}(2)_L$, the precise bounds can be found in~\cite[\S 5]{Davighi:2023xqn}). In this case, the instanton effects coming from ${\rm SU}(2)_X^{[1]}$ take centre stage; as we continue to emphasize, the resulting bounds are weakly sensitive to the scale, but very strongly sensitive to the gauge coupling, so they do not decouple when we take $\Lambda_{12} = 1000$ TeV.

\begin{figure}[t]
    \centering
    \includegraphics[width=0.48\linewidth]{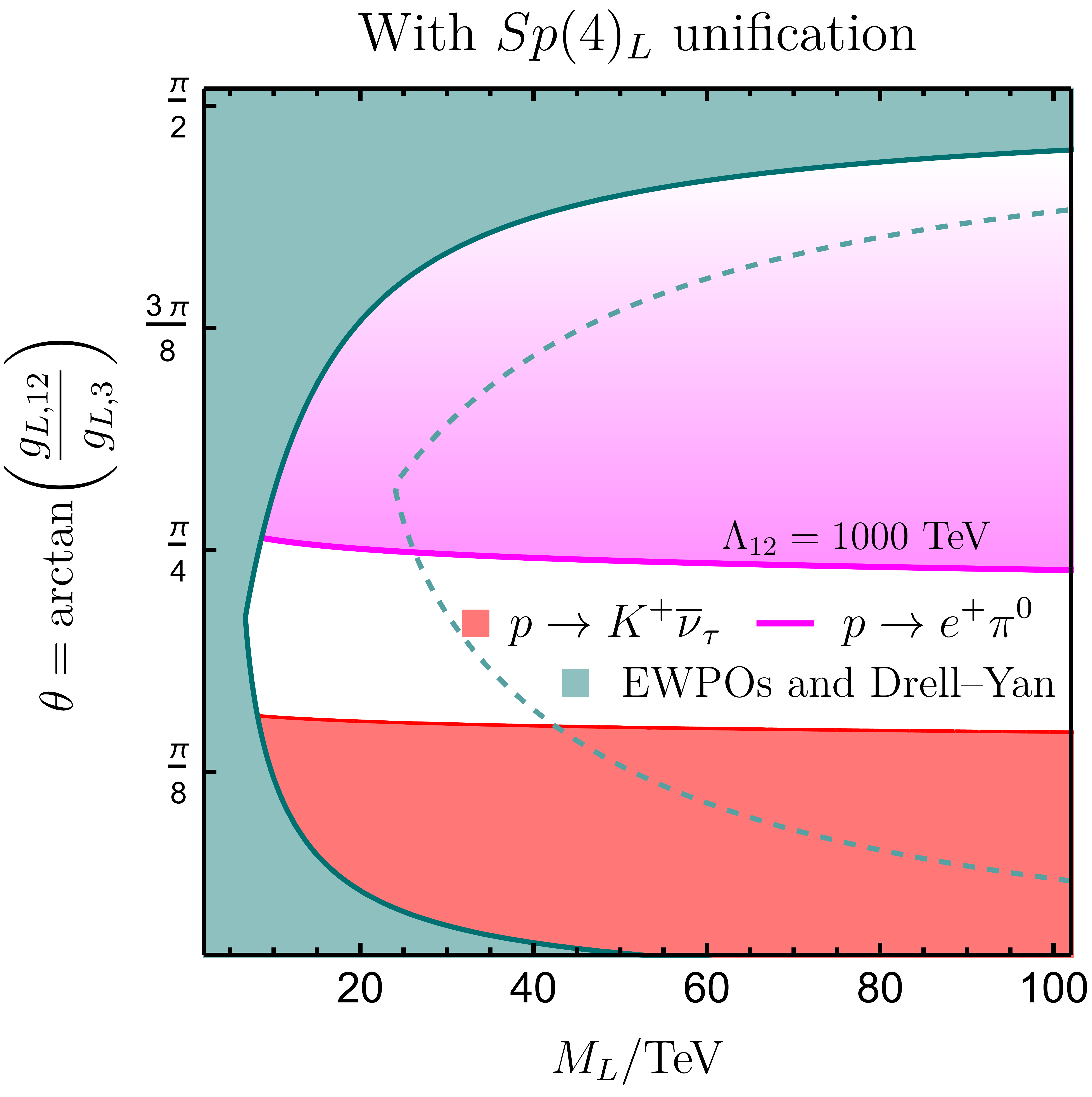}
    \hfill
    \includegraphics[width=0.48\linewidth]{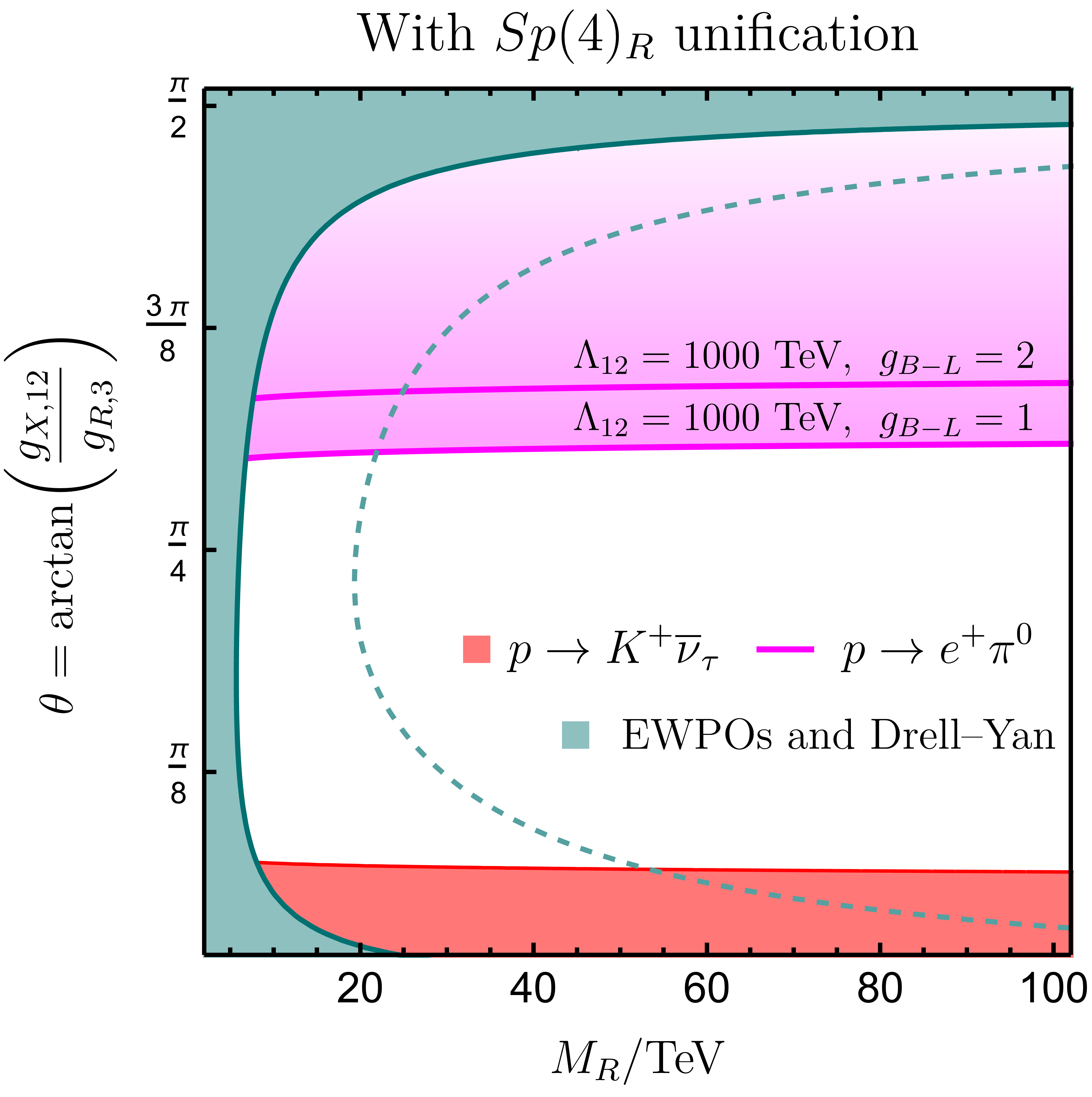}
    \caption{
    The red and pink curves show the bounds from $p\to K^+\bar\nu$ and $p\to\pi^0e^+$ in flavour deconstruction models, coming from ${\rm SU}(2)_X^{[3]}$ and ${\rm SU}(2)_X^{[1]}$ instantons respectively, for $X=L$ (left panel) and $X=R$ (right).
    The bounds coming from the high scale layer are computed given the assumptions set out in the main text: in particular, the [12] deconstruction step occurs at
    $\Lambda_{12}=1000\,\mathrm{TeV}$ and re-unification into $\mathrm{Sp}(4)_{L,R}^{[12]}$ occurs at $\Lambda_{\rm Sp}=5\Lambda_{12}$.  In the RH panel, the lower (upper) pink curve corresponds to $g_{B-L}(\Lambda_{12})=1$ ($2$), as indicated. Points above each pink curve violate the proton decay bound or the gauge coupling matching conditions for that benchmark. The solid and dashed teal contours show the stronger of the EWPO and Drell--Yan bounds at each $\theta$, for current data and FCC-ee and HL-LHC projections, respectively.
    (For the left-hand plots these regions show a `kink' where the two different constraints intersect; for the right-hand plots there is no kink, because the bound is actually everywhere determined by the EWPO constraint.)
    }
    \label{fig:pheno_highscale}
\end{figure}

To show these bounds, we choose to plot them on the same $(M, \theta)$ axes that we introduced for the $\Lambda_3$ layer. The point is that these $\Lambda_{12}$-derived instanton effects, which recall give rise to $p \to \pi^0 e^+$ decay, give a more-or-less direct constraint on the $g_{12}$ gauge coupling. This maps to an {\em upper} bound on the mixing angle $\theta = \arctan(g_{12}/g_3)$, which is again more-or-less flat in $M_X$. So, we emphasize that in Fig.~\ref{fig:pheno_highscale} we are plotting bounds from the {\em high} scale dynamics in the plane of couplings of the {\em low} scale gauge bosons.

In order to get these bounds, we need to make more assumptions than we did in \S \ref{sec:lowscalepheno}. This is because we are distilling the $\Lambda_{12}$ layer of new physics into a single instanton-induced signal, plotted in terms of the low-energy couplings as mentioned.
To be concrete, we set out the following benchmark scenario:
\begin{itemize}
    \item We fix $\Lambda_{12}=1000$ TeV. As mentioned, this ensures the gauge bosons generated at the high scale do not fall foul of the strong constraints from kaon-mixing or $D$-mixing.
    \item We take $\Lambda_{\rm Sp} = 5 \Lambda_{12}$. 
    As discussed in \S \ref{sec:unification}, this sits at the lower edge of values motivated by realistic flavour models, for which we checked the contributions from ${\rm Sp}(4)_X$ instantons are small (percent-level) corrections to the leading effect. The main consequence, therefore, of choosing $\Lambda_{\rm Sp}$, is to set the scale at which $g_1=g_2$. 
    \item Relatedly, we take the minimal number of extra fields needed for a realistic flavour model, as discussed in \S \ref{sec:unification}. This affects the phenomenology through the RG running of the couplings, to which the bounds are very sensitive.
    \item We again choose down-alignment for the SM fermions in the LH scenario and vanishing RH flavour rotations and heavy RH neutrinos in the RH scenario.
    \item For the RH scenario, we also need to choose a value for the $g_{B-L}$ gauge coupling that we assume participates in the symmetry linking via the pattern in~\eqref{eq:R1R2}. We indicate the contours for two values of this coupling in Fig.~\ref{fig:pheno_highscale} (right panel).
\end{itemize}

With this setup, we show in Fig.~\ref{fig:pheno_highscale} the bounds coming from $p \to \pi^0 e^+$ induced by the ${\rm SU}(2)_X^{[1]}$ instantons.
On the same plot, we show the combined constraint from collider bounds (the same as in Fig.~\ref{fig:pheno_lowscale}) in light turquoise, and the same $p \to K^+ \bar\nu$ bounds coming from the ${\rm SU}(2)_X^{[3]}$ instantons in red.
The plots, for both the LH and RH scenarios, demonstrate that proton decay measurements can distinguish between different UV completions of the very same low-energy spectrum, even with the UV layer of new physics taken above the scale probed by the most sensitive flavour observables.
Consider, for instance, the LH scenario, where the deconstruction of $\mathrm{SU}(2)_L^{[12]}$ into $\mathrm{SU}(2)_L^{[1]}\times\mathrm{SU}(2)_L^{[2]}$ allows each factor to generate a dimension-six operator. In particular, the first-family instanton mediates $p\to\pi^0e^+$ at tree level, with essentially no flavour suppression.

This additional contribution to proton decay from the first-family site now allows the gauge mixing angle to be constrained from both directions: increasing $\theta$ suppresses the third-family contribution to $p\to K^+\bar\nu_\tau$, but simultaneously increases $g_{L,12}$ or $g_X$ at $\Lambda_3$. Since we assume unification, and hence $g_1=g_2$ at the high scale $\Lambda_{\rm Sp}$, this, in turn, enhances the first-family contribution to $p\to\pi^0e^+$. The LH scenario is particularly constrained, again due to $g_L>g_Y$. In the RH scenario, increasing $g_{B-L}$ allows for smaller values of $g_1$ and $g_2$ at fixed $g_X$, explaining the relative position of the two pink curves.

Notice also the opposite slopes of the pink curves in the two panels. This difference is the result of RGE running of the gauge couplings, and is something of an artefact of the way we have chosen to plot the constraints. At fixed $\theta$ and $\Lambda_{12}$, increasing $M_L$ or $M_R$ raises $\Lambda_3$, thereby shortening the interval over which the gauge couplings run. Since $\mathrm{SU}(2)_L^{[12]}$ is asymptotically free, this results in a larger $g_{L,12}(\Lambda_{12})$, which strengthens the proton decay bound. Conversely, since $g_X$ increases towards the UV, a shorter running interval results in a smaller $g_X(\Lambda_{12})$, weakening the bound at fixed $g_{B-L}$. Equivalently, increasing $\Lambda_{12}$ further weakens the LH constraint, as asymptotic freedom reinforces the scale suppression of the instanton amplitude. Remarkably, in the RH scenario, the growth of $g_X(\Lambda_{12})$ can more than compensate for the power suppression from the scale, leading to a stronger bound on $\theta$ despite the higher symmetry-breaking scale.

The complementarity between the different bounds is, again, quite remarkable. For low masses, the interplay with EWPOs is particularly striking in the LH scenario, where FCC-ee and the HL-LHC would together probe the entire range of $\theta$ allowed by proton decay for $M_L$ up to about $ \sim 25\,\mathrm{TeV}$. At higher masses, $M_{L,R}\sim100\,\mathrm{TeV}$, well beyond their projected reach, the two proton decay searches alone still impose stringent bounds on $\theta$, namely 
\begin{equation}
    0.44 \lesssim \theta \lesssim 0.80     
    \qquad \text{(LH scenario)}\, ,
\end{equation}
and
\begin{equation}
    0.22 \lesssim \theta \lesssim1
    \qquad \text{(RH scenario)}\, .
\end{equation}
Again, this is driven by the exponential dependence of the instanton amplitudes on the gauge coupling, which overpowers the conventional scale suppression that we expect for perturbative effects.

Motivated by some desire for model-independence, and analogously to \cref{sec:lowscalepheno}, we have not included any VLFs in this analysis. It is sufficient to recall that the exponential dependence of the instanton amplitude on the gauge coupling means that any additional suppression of the proton decay bounds can be easily compensated by a modest shift in the angle $\theta$. To illustrate this point, we find that the addition of a vector-like quark with a mass $\sim \Lambda_3$ relaxes the bound on $\theta$ by at most $15\% $ for $M_L \sim 10$ TeV in the LH scenario. We stress that this particular benchmark choice is extremely conservative from the perspective of models of flavour deconstruction, as these VLFs typically have masses around or above $\Lambda_{12}$ in order to explain the Yukawa hierarchies. For masses sufficiently above $\Lambda_{12}$, they effectively decouple from the light-family instantons, removing the suppression in the proton decay amplitude. We also note that the addition of a VLF has a smaller impact on the pink curves in the RH scenario, since the change in the gauge running between $\Lambda_3$ and $\Lambda_{12}$ partially compensates for the suppression of the instanton amplitude.\footnote{In some cases ({\em e.g.} a vector-like lepton), this compensation can even dominate over the suppression from the mass insertions, and therefore imply that the addition of a VLF actually \emph{enhances} proton decay and therefore makes the bound stronger.}

We close this section by discussing the extent to which our results rely on the assumption of re-unification at the scale $\Lambda_{\rm Sp}$. As explained in \cref{sec:unification}, direct $\mathrm{Sp}(4)$ instantons have a negligible impact on the bounds, and the main effect of re-unification is to impose $g_1=g_2$ at that matching scale. Even without this assumption, the matching condition implies $g_{L,12}<g_1$ or $g_X<g_1$ at $\Lambda_{12}$, such that the pion channel alone would set an upper bound on $\theta$, regardless of whether or not the light-family groups are re-unified in the UV.\footnote{The $p\to K^+\bar\nu$ limit is inclusive in neutrino flavour, yet we compared it separately to the rate induced by each site, which is specific to a particular neutrino flavour. For $g_1=g_2$, the pion bound ensures that the second-family contribution to the inclusive rate is negligible, and that applying the limit separately to each instanton-induced decay is perfectly consistent. In the absence of re-unification, this need no longer be the case, and the contributions from the different neutrino flavours must be summed at the rate level.}
Moreover, we note that re-unification is a rather conservative choice from the perspective of instanton phenomenology, as the condition $g_1=g_2$ minimises the larger of the two gauge couplings (considering all the other couplings fixed). In the absence of re-unification, decreasing $g_1$ to suppress $p\to\pi^0e^+$ necessarily increases $g_2$. In the LH scenario, the tree-level decay $p\to K^0\mu^+$ then rapidly becomes constraining, despite the Cabibbo suppression of the amplitude. There is more freedom in the RH scenario, where $p\to K^+\bar\nu_\mu$ arises only at two loops. Nevertheless, we find that omitting re-unification of the light family sites in the UV can relax the bound on $\theta$ by at most a few percent. 

The crucial feature underlying the additional bound at large $\theta$ is therefore simply the presence (or not) of separate non-Abelian gauge groups acting on the two light families. In particular, a purely Abelian deconstruction of hypercharge, as in {\em e.g.} the `tri-hypercharge' model~\cite{FernandezNavarro:2023rhv} or in `minimal flavour deconstruction'~\cite{Barbieri:2023qpf}, would avoid this bound altogether.

Finally, we remark that our results complement those of the recent paper~\cite{Koren:2026sbx}, where instanton-induced proton decay was studied in a model of electroweak flavour unification based on ${\rm SU}(4) \times {\rm Sp}(6)_L \times {\rm Sp}(6)_R$~\cite{Davighi:2022fer}, broken directly to the SM at a single high scale. In their scenario, unification directly fixes the $\mathrm{Sp}(6)_L$ gauge coupling by $g_L$, and flavour constraints push the unification scale beyond the reach of proton decay searches. In this work, we have studied models of flavour deconstruction where the intermediate scales introduced to address the observed hierarchies in fermion masses and mixings allow for considerably larger and family-dependent gauge couplings. As we have shown, the resulting exponential enhancement of the instanton effects implies that proton decay searches are sensitive to flavour dynamics even at scales much higher than the TeV.


\section{Summary and Outlook} \label{sec:conc}

In the Standard Model, electroweak instanton effects are exponentially suppressed owing to the smallness of $g_L$, while the flavour universality of $\mathrm{SU}(2)_L$ requires all three fermion families to generate the corresponding 't~Hooft vertex and hence forbids proton decay. In this work, we have studied how these conclusions can change in models of flavour deconstruction motivated by the SM and BSM flavour problems. In particular, an $\mathrm{SU}(2)$ factor acting on a single family can have a considerably larger gauge coupling and generates, via instantons, a dimension-six 't~Hooft vertex with $\Delta B=1$. We have computed these contributions at each stage of deconstruction and derived the bounds coming from proton decay, which are remarkably insensitive to both the scale of symmetry breaking and the flavour suppression as a consequence of the exponential sensitivity of the instanton amplitude to the gauge coupling. 

For deconstructed $\mathrm{SU}(2)_L$, these effects are unavoidable and the bounds are particularly stringent. Even in the favourable scenario of down alignment, SM flavour breaking alone is sufficient to induce $p \to K^+ \bar \nu_\tau$ at two loops via the third-family vertex. Deconstructing also the gauge factors acting on the light families allows the first-family vertex to mediate $p \to \pi^0 e^+$ already at tree level. These two channels constrain the gauge mixing angle from opposite sides, and, together with EWPO and Drell-Yan constraints, give particularly stringent and complementary constraints on the parameter space for LH deconstruction.

Models of $\mathrm{SU}(2)_R$ deconstruction have more freedom to avoid the bounds from proton decay. Even though the bounds from the first-family vertex are comparable to those in the LH scenario, the lower bound on $\theta$ from the third-family instanton is weaker, mainly because $g_Y < g_L$. Moreover, the fact that an additional gauge coupling appears in the matching condition, namely $g_{B-L}$, allows more freedom to relax the upper bound on $\theta$, while the CKM matrix leaves the right-handed rotations entirely unconstrained. Perhaps most importantly, we should remember that a purely Abelian deconstruction of hypercharge, which is arguably most attractive given it can accommodate the mass splitting between top and bottom quarks, can avoid all these instanton effects altogether.

To wrap up, 
we find it particularly striking that in models of flavour deconstruction, where baryon number is conserved at the perturbative level, the very gauge interactions introduced to explain the SM flavour hierarchies feature non-perturbative effects inducing proton decay. Searches for proton decay can thus probe the scales of flavour deconstruction, even when these scales lie well beyond the projected reach of HL-LHC and FCC-ee.




\acknowledgments

We are grateful to the Cambridge Pheno Working group for discussions, and thank Seth Koren for correspondence regarding this project. The work of JD was supported by the Science and Technology Facilities Council (STFC) through an Ernest Rutherford Fellowship, under grant UKRI/ST/C002428/1, and was partially supported by the STFC HEP consolidated grant ST/X000664/1.  M.P. is supported by an SNSF postdoctoral Mobility fellowship (239322).

\appendix
\newpage
\section{\texorpdfstring{$\mathrm{Sp}(4)$}{Sp(4)} instantons}
\label{app:sp4}

In this Appendix, we provide further details on the computation of the $\mathrm{Sp}(4)$ instanton amplitude. The first two families transform as fundamentals under the group, and are embedded as $Q^a=(u_1^a,d_1^a,u_2^a,d_2^a)^T$ for quarks and
$L=(\nu_1,\ell_1,\nu_2,\ell_2)^T$ for leptons. In the following, we omit the chirality, which is the same for all the fermions in the operator.

As described in \S \ref{sec:inst}, for a general gauge group $G$ the topology of a 4-d instanton is determined by a map
    $S^3 \to G$,
corresponding to a gauge field profile at infinity that is pure gauge, {\em viz.}
$A \to g^\dagger dg$.
For $SU(2)$, this was just a map
   $g: S^3 \to S^3$, 
which is determined up to homotopy by a single winding number, captured by the homotopy group $\pi_3(SU(2)) = \pi_3 (S^3) = \mathbb{Z}$.

We now consider the case $G={\rm Sp}(4)$. We can relate this to the ${\rm SU}(2)$ case, by choosing an embedding of the latter as a subgroup of the former, and using the standard fibre bundle for a coset space:
\begin{equation}
    S^3 \cong {\rm SU}(2) \hookrightarrow {\rm Sp}(4) \to \frac{{\rm Sp}(4)}{\rm{SU}(2)} \cong S^7
\end{equation}
From here, there is a long exact sequence in homotopy groups, which has a segment
\begin{equation}
    \dots \to 
    \pi_4(S^7) \to \pi_3(S^3) \to 
    \pi_3({\rm Sp}(4)) \to \pi_3(S^7) 
    \to \dots,
\end{equation}
which is
\begin{equation}
    0 \to \pi_3(S^3) \to \pi_3({\rm Sp}(4)) \to 0 \,.
\end{equation}
Exactness implies $\pi_3(S^3) \xrightarrow{\sim} \pi_3 ({\rm Sp}(4)) \cong \mathbb{Z}$.
This means every non-trivial instanton in ${\rm Sp}(4)$ can be obtained from an ${\rm SU}(2)$ instanton, given an initial choice of ${\rm SU}(2)$ subgroup -- of which there are many possible choices. 
In this Appendix, we show how to account for this extra step of averaging over ${\rm SU}(2)$ subgroups of ${\rm Sp}(4)$, wherein there is a further complication due to spontaneous symmetry breaking, which requires a projection onto a particular ${\rm SU}(2)$ subgroup before the averaging step. 

In the context of our flavour deconstruction models, in which the first two generations of $SU(2)_{L,R}$ doublets are packaged into a fundamental of ${\rm Sp}(4)$, the question of choosing an ${\rm SU}(2)$ subgroup on which to orient an instanton corresponds to choosing a particular linear combination of the two generations to generate an ${\rm SU}(2)$ subspace.
That linear combination determines both the fermion vertex and the suppression factor that appears in the scalar action. A related computation of instanton-induced proton decay in $\mathrm{Sp}(6)$, which unifies all three generations in a similar way~\cite{Kuo:1984md,Davighi:2022fer}, was recently presented in Ref.~\cite{Koren:2026sbx}. This accounts for the dependence of the flavour structure of the instanton vertex on the symmetry-breaking scalar vevs, in that even richer case. 

Before getting stuck into the details of the computation, we first set out some useful notation.
We write $\epsilon=i\sigma_2$ and $J=\mathrm{diag}(\epsilon,\epsilon)$, where $J$ is the invariant antisymmetric tensor of $\rm{Sp}(4)$, and contracts two $\mathbf{4}$ into a singlet, in the same way that $\epsilon$ contracts two $\rm{SU}(2)$ doublets into a singlet. The two-dimensional complex subspace of the $\mathbf4$ acted upon by the instanton is spanned by a unit vector $z$ and its symplectic partner, which can be chosen as $-Jz^*$. An orthonormal frame $E$ for this subspace, and the projector $P$ onto it, can be written as
\begin{equation}
 E=\begin{pmatrix}\sqrt{t}\,\mathbf1_2\\ \sqrt{1-t}\,V\end{pmatrix},
 \qquad P=EE^\dagger,\qquad 0\leq t\leq1,\quad V\in\mathrm{SU}(2).
 \label{eq:sp4-frame}
\end{equation}
More precisely, for a unit vector $z \in \mathbb{C}^4$, $t$ is the fraction of the squared norm in the subspace of the first family, while $1-t$ is the remaining fraction in the subspace of the second family. $V$ is an $\rm{SU}(2)$ matrix that measures the relative rotation between the two family components. For any given doublet $\xi$, the corresponding vector in the instanton plane is
\begin{equation}
E \xi=\binom{\sqrt{t} \xi}{\sqrt{1-t} V \xi} \,,
\end{equation}
and $t$ measures how much of the doublet lies in each family, while $V$ measures how the components in family two are aligned with those in family one. 

We next set out the details of the calculation. First in \S \ref{app:SU2_sub} we recall the averaging step over ${\rm SU}(2)$ collective coordinates (used already in \S \ref{sec:inst} in the main text), given a fixed ${\rm SU}(2)$ subgroup. Then in \S \ref{app:scalar-supp} we will do the projection and average over ${\rm SU}(2)$ subgroups in ${\rm Sp}(4)$.

\subsection{Integral within an ${\rm SU}(2)$ subspace } \label{app:SU2_sub}

We first fix the instanton plane $P$ and average over the orientation of the instanton within that plane. This orientation is described by a matrix $U\in\mathrm{SU}(2)$ with first column $(a,b)^T$. Since our operator contains four insertions of fermion zero modes, we need to compute the fourth moment of the orientation integral. For this, we use the Haar measure on $\rm{SU}(2)$, normalized as $\int dU =1$. At fixed $P$, it averages over the orientation of the instanton within that plane. The fourth moment is given by
\begin{equation}
\int_{\mathrm{SU}(2)} dU\,
 \underbrace{U_{i_1j_1}}_{q^a}
 \underbrace{U_{i_2j_2}}_{q^b}
 \underbrace{U_{i_3j_3}}_{q^c}
 \underbrace{U_{i_4j_4}}_{L},
 \label{eq:Haarintegral}
\end{equation}
where the same matrix $U$ acts on each fermion of the operator. The Haar measure picks $(a,b)$ uniformly on $S^3 \subset \mathbb{C}^2$, and can be written as $dU \propto \delta(|a|^2+|b|^2-1)d^2ad^2b$. The indices $i_r$ label the weak component, while $j_r$ label the spinor components. Since the Haar measure is invariant under $\rm{SU}(2)$, a nonzero integral requires two upper and two lower components. An external $\ell$ therefore selects the quark content $uud$, while an external $\nu$ selects $udd$. In each case the three possible placements of up and down quarks are related by permutations of the color indices, and the relative sign is fixed by $\epsilon_{ij}q^{ci}L^j=u^c\ell-d^c\nu$. Consequently, there is only one common normalization for the instanton operator to compute.

To obtain this normalization, we choose the ordering of the external fields as $u^1 u^2 d^3 \ell$, where superscripts denote colour. The weak components are $(1,1,2,2)$, and the 
integral \cref{eq:Haarintegral} is therefore symmetric under $j_1\leftrightarrow j_2$ and $j_3\leftrightarrow j_4$. Each symmetric pair transforms as a triplet, and two triplets can form a singlet in only one way, so only one nonzero spinor component is needed to determine the normalization coefficient. We chose the spin components $(1,2,1,2)$, so that the ordering is $M\equiv u^1_1 u^2_2 d^3_1 \ell_2$. Substituting in \cref{eq:Haarintegral} gives 
\begin{equation}
\int_{\mathrm{SU}(2)} d U \underbrace{U_{11}}_{u_1^1} \underbrace{U_{12}}_{u_2^2} \underbrace{U_{21}}_{d_1^3} \underbrace{U_{22}}_{\ell_2} = -\int_{\mathrm{SU}(2)} d U|a|^2|b|^2=-\int_0^1 d y y(1-y)=-\frac{1}{6} \,,
\label{eq:factor16}
\end{equation}
where we defined $y=|a^2|$ and used the unitarity of $U$. The ordering of the fields in the instanton operator is instead $\epsilon_{abc}(u^a d^b)(u^c\ell)$, where the only term contributing to $M$ is $(u^2d^3)(u^1\ell)\supset  -u^2_2d^3_1u^1_1\ell_2=-M$. Matching the structure of the operator to our result cancels the minus sign and we obtain the orientation factor $+1/6$ for $\rm{SU}(2)$, as indicated in \cref{eq:instantonWC}~\cite{Fuentes-Martin:2014fxa}. For $\mathrm{Sp}(4)$ this result holds at fixed $P$, and the remaining average over all $P$ determines the coefficients of the different family contractions.

\subsection{Projecting and averaging over ${\rm SU}(2)$ subgroups  } \label{app:scalar-supp}

Having performed the average over $U$ at fixed $P$, we can now integrate over the choice of ${\rm SU}(2)$ instanton plane within ${\rm Sp}(4)$. 
For fixed size $\rho$, each plane enters with an exponential suppression factor $e^{-S_{\rm scalar}(\rho,P)}$, where the scalar action is determined by the vevs. To leading order in that action, the vev of a complex doublet $\phi$ of the embedded $\rm{SU}(2)$ contributes $2\pi^2\rho^2 \phi ^\dagger \phi$, while a singlet contributes zero \cite{Fuentes-Martin:2014fxa}.

We illustrate the idea with a few examples.
We consider first a fundamental vev $v_{\mathbf{4}}$ of $\mathrm{Sp}(4)$. (This is not of direct relevance to the actual symmetry breaking pattern used by our flavour deconstruction models, but it is a useful illustration.)
Using the fact that the columns of $E$ in \cref{eq:sp4-frame} span the instanton plane, the relevant doublet is $\phi_{\mathbf{4}} = E^\dagger v_{\mathbf{4}}$. Thus, for any number of independent fundamentals,
\begin{equation}
 S_{\mathbf 4}(\rho,P)
 =2\pi^2\rho^2\sum_i \|E^\dagger v_{\mathbf{4},i}\|^2
 =2\pi^2\rho^2\sum_i v_{\mathbf{4},i}^\dagger P v_{\mathbf{4},i} \,.
 \label{eq:sp4-fund-action}
\end{equation}
All vevs are projected onto the same plane, and their square norms simply add in the exponent. In particular, consider two fundamental vevs, aligned entirely along the first and second family subspaces, with norms $v_{\mathbf{4}}/\sqrt{2}$ and $w_{\mathbf{4}}/\sqrt{2}$. Their contribution is weighted by their respective overlap with the instanton plane, 
\begin{equation}
    S_{\mathbf4}(\rho,t)=\pi^2\rho^2
 \bigl[v_{\mathbf{4}}^2t+w_{\mathbf{4}}^2(1-t)\bigr].
\end{equation}
where recall the parameter $t \in [0,1]$ determines this overlap.

We now turn to a case that is more interesting for flavour models, where a real $\mathbf5$ with vev $v_{\mathbf{5}}$ spontaneously breaks $\rm{Sp}(4) \to \rm{SU}(2) \times \rm{SU}(2)$. This vev can be represented in matrix form, given an initial choice of basis, via $\Sigma=v_{\mathbf{5}}\,\mathrm{diag}(\mathbf1_2,-\mathbf1_2)$, with $\mathrm{tr}(\Sigma^2)/4=v_{\mathbf{5}}^2$. Relative to the instanton plane, the $\mathbf{5}$ decomposes as $(\mathbf1,\mathbf1)\oplus(\mathbf2,\mathbf2)$. The singlet contribution is simply 
\begin{equation}
    E^\dagger\Sigma E
 =\bigl[t v_{\mathbf{5}}-(1-t)v_{\mathbf{5}}\bigr]\mathbf1_2
 =v_{\mathbf{5}}(2t-1)\mathbf1_2 .
\end{equation}
The remaining four real components form a complex doublet $\phi_\mathbf{5}$, and contribute via $2\phi_\mathbf{5}^\dagger \phi_\mathbf{5}=v_{\mathbf{5}}^2[1-(2t-1)^2]=4v_{\mathbf{5}}^2t(1-t)$. The total scalar suppression considering both scalar representations is therefore
\begin{equation}
    e^{-S_{\rm scalar}(\rho,t)}=e^{-\pi^2\rho^2 F_{\rm eff}^2(t)},
 \qquad
 F_{\rm eff}^2(t)=v_{\mathbf{4}}^2t+w_{\mathbf{4}}^2(1-t)+4v_{\mathbf{5}}^2t(1-t)\,.
 \label{eq:sp4-Feff}
\end{equation}
In the case of interest i.e. a single real $\mathbf5$ vev $v_{\mathbf5}$, which
breaks $\mathrm{Sp}(4)$ to $\mathrm{SU}(2)_1\times\mathrm{SU}(2)_2$, the scalar weight of
an instanton of size $\rho$ is simply
\begin{equation}
 e^{-S_{\mathbf{5}}(\rho,t)}
 =e^{-4\pi^2\rho^2v_{\mathbf5}^2\,t(1-t)}\,.
\end{equation}
\subsection{Flavour contractions}
The fact that the instanton can select different planes within $\rm{Sp}(4)$ implies that the WC of the instanton operator will depend on the flavour contraction. We denote by $r$ the family of the two quarks in the first bilinear and $s$ the family of the
quark and lepton in the second. Suppressing spinor indices, we write
\begin{equation}
 \mathcal L_I\supset\sum_{r,s=1}^{2}C_{rs}\,\mathcal O_{rs}
 +\mathrm{h.c.},\qquad
 \mathcal O_{rs}=\epsilon_{abc}(u_r^a d_r^b)
 \bigl[(u_s^c\ell_s)-(d_s^c\nu_s)\bigr]\,.
 \label{eq:sp4-family-ops}
\end{equation}
The WC is given by
\begin{equation}
\mathbf{C}\equiv \begin{pmatrix} C_{11} & C_{12} \\ C_{21} & C_{22} \end{pmatrix}
 =
 \int_0^1\!dt\,6t(1-t)\,
 \begin{pmatrix}
  t^2/6       & t(1-t)/4 \\[2pt]
  t(1-t)/4    & (1-t)^2/6
 \end{pmatrix} \times \mathcal{I}(t)\,,
 \label{eq:sp4-family-matrix}
\end{equation}
where $\mathcal{I}(t)$ denotes the integral and factors common to all flavour contractions entering in the computation of the instanton amplitude, including the scalar suppression calculated in the previous section. The factor $6t(1-t)\,dt$ is the normalized measure for a given plane. Each external fermion from the first family contributes an overlap $\sqrt t$, and each from the second family contributes $\sqrt{1-t}$. Thus four fermions from the same family give $t^2$ or $(1-t)^2$, multiplying the single-family orientation factor $1/6$ derived above. For a mixed contraction there are two fermions from each family, giving $t(1-t)$. The factor of $1/4$ originates from the two averages, $\int dU\,U_{i\alpha}U_{j\beta}=\epsilon_{ij}\epsilon_{\alpha\beta}/2$, that factorize for each family. 

As a cross-check, the orientation factors in \cref{eq:sp4-family-matrix} can also be recovered from the
flavour tensor derived in Ref.~\cite{Koren:2026sbx}. In their notation, our parametrisation corresponds to $T_{11}=t$, $T_{22}=1-t$ and $T_{12}=\sqrt{t(1-t)}\,\mathrm{tr}(V)/2$. Since the scalar action induced by the single $\mathbf{5}$
vev is independent of the relative orientation $V$, the Haar
average gives $\langle T_{12}^2\rangle_V=t(1-t)/4$, reproducing both the diagonal and off-diagonal entries
of \cref{eq:sp4-family-matrix}.

\subsection{Instanton amplitude for \texorpdfstring{$\mathrm{Sp}(4) \to \mathrm{SU}(2) \times \mathrm{SU}(2)$}{Sp(4) -> SU(2) x SU(2)}} 

Finally, we are ready to treat
our case of primary interest for electroweak flavour unification (in the light generations), whereby a single $\mathbf5$ vev breaks $\mathrm{Sp}(4)$ to $\mathrm{SU}(2)_1\times\mathrm{SU}(2)_2$. In this case, the integral over the $t$-dependent part of the WC is 
\begin{equation}
\mathbf{W}(\xi)=\int_0^1 dt \, 6 t(1-t) e^{-4 \xi t(1-t)}\left(\begin{array}{cc}
t^2 / 6 & t(1-t) / 4 \\
t(1-t) / 4 & (1-t)^2 / 6
\end{array}\right)=\left(\begin{array}{cc}
\frac{F_2(\xi)}{12}-\frac{F_3(\xi)}{30} & \frac{F_3(\xi)}{20} \\
\frac{F_3(\xi)}{20} & \frac{F_2(\xi)}{12}-\frac{F_3(\xi)}{30}
\end{array}\right)\,,
\end{equation}
where $\xi \equiv \pi^2\rho^2v_\mathbf{5}^2$ and
where $F_n(\xi) \equiv {}_1F_1(n;n+1/2;-\xi)$ is the confluent hypergeometric form. The remaining integral over $\rho$ is
\begin{equation}
\mathbf{C}(\Lambda)=\frac{(2 \pi)^4 \mathcal{C}_I}{g^{12}} e^{-8 \pi^2 / g^2+i \vartheta_G} \int_0^{\infty} d \rho \rho(\rho \Lambda)^{\beta_g^{(0)}} \mathcal{R}(\rho) \mathbf{W}\left(\pi^2 \rho^2 v_\mathbf{5}^2\right)\prod_{j=1}^{N_{\mathrm{VLF}}}\left(M_j \rho\right) \,,
\label{eq:sp4instantonintegral}
\end{equation}
where $ \mathcal{C}_I$ for $\rm{Sp}(4)$ is 
\begin{equation}
    \mathcal{C}_I=\frac{\left(8 \pi^2\right)^6}{24 \pi^2} \exp \left[-a_1+(N_f-n_4 -n_5-2)a_{1/2}\right]\,,
\end{equation}
with $n_{4,5}$ counting respectively the number of complex scalars $\mathbf{4}$ and real scalars $\mathbf{5}$. The one-loop and two-loop beta functions are given by 
\begin{equation}
\begin{aligned}
\beta_g^{(0)} & =11-\frac{N_f}{3}-\frac{n_4+n_5}{6}, \\
\beta_g^{(1)} & =102-\frac{25}{4} N_f-\frac{7}{2} n_4-5 n_5 .
\end{aligned}
\end{equation}
As for \cref{eq:instantonWC}, the integral in \cref{eq:sp4instantonintegral} can be computed analytically in the limit $\frac{\beta_g^{(0)} g^2}{8 \pi^2} \ln (\rho \Lambda) \ll1$, and yields
\begin{equation}
    \mathbf{C}(\Lambda) \simeq  \frac{(2 \pi)^4 \mathcal{C}_I\Gamma\left(s_\delta\right) \Lambda^{\beta_g^{(0)}+\delta^{(1)}}e^{-8 \pi^2 / g^2+i \vartheta_G}}{2 g^{12}\left(2 \pi v_\mathbf{5}\right)^{2 s_\delta}}  \left(\begin{array}{cc}
B\left(4-s_\delta, 2-s_\delta\right) & \frac32B\left(3-s_\delta, 3-s_\delta\right) \\
\frac32B\left(3-s_\delta, 3-s_\delta\right) & B\left(4-s_\delta, 2-s_\delta\right)
\end{array}\right) \prod_{j=1}^{N_{\mathrm{VLF}}} M_j\,,
\label{eq:WCSp4}
\end{equation}
where $B(a,b)$ is the Euler beta function.
The range of convergence is $0<s_\delta<2 (3)$ for the diagonal (off diagonal) entries, where $s_\delta \equiv (2+\beta_g^{(0)}+N_{\mathrm{VLF}}+\delta^{(1)})/2$ and $\delta^{(1)}$ is given in \cref{eq:defdelta}.

However, we should consider also that small instantons are sensitive to the full UV theory, while large instantons, sensitive to the IR, are dominated by those of the two remaining $\rm{SU}(2)$ subgroups. We should therefore cut the $\rho$ integral at $\rho=1/\Lambda_{\rm Sp}$: for small instantons ($\rho < 1/\Lambda_{\rm Sp}$), we integrate over all orientations of the $\rm{Sp}(4)$ theory, while for $\rho > 1/\Lambda_{\rm Sp}$, we use the large instantons of the low-energy theory. Consequently, \cref{eq:WCSp4} becomes 
\begin{equation}
\mathbf{C}^{\mathrm{small}}\left(\Lambda_{\rm Sp}\right) \simeq \frac{(2 \pi)^4 \mathcal{C}_I}{g_4^{12} \Lambda_{\rm Sp}^2} e^{-8 \pi^2 / g_4^2+i \vartheta_G} \left(\begin{array}{cc}
\frac{h_2(s_\delta)}{12}-\frac{h_3(s_\delta)}{30} & \frac{h_3(s_\delta)}{20} \\
\frac{h_3(s_\delta)}{20} & \frac{h_2(s_\delta)}{12}-\frac{h_3(s_\delta)}{30}
\end{array}\right)\prod_{j=1}^{N_{\mathrm{VLF}}} \frac{M_j}{\Lambda_{\rm Sp}} \,,
\label{eq:sp4WCapprox}
\end{equation}
where the integral over $\rho$ was performed over $0 <\rho < 1/\Lambda_{\rm Sp}$ and where we also defined 
\begin{equation}
   h_n(s) \equiv \frac{1}{2s}{}_2F_2\left(\begin{array}{c}
n, s \\
n+\frac{1}{2}, s+1
\end{array} ;-\left(\frac{\pi v_\mathbf{5}}{\Lambda_{\rm Sp}}\right)^2\right) \,,
\end{equation}
with ${}_2F_2$ the generalized hypergeometric function. The subsequent $\rm{SU}(2)$ instanton integral therefore starts at $\rho=1/\Lambda_{\rm Sp}$ and extends to $\rho=1/\Lambda_{12}$, where $\rm{SU}(2)^{[1]} \times \rm{SU}(2)^{[2]}$ breaks to its diagonal subgroup $\rm{SU}(2)^{[12]}$. In the limit where the two breaking scales are well separated, {\em i.e.} $\Lambda_{\rm Sp} \gg \Lambda_{12}$, starting the $\rm{SU}(2)$ instanton integral at $\rho=0$ only amounts to a relative correction of $(\pi \Lambda_{12}/\Lambda_{\rm Sp})^{2s_\delta}/\Gamma(s_\delta+1)$, where $s_\delta$ is now evaluated with the field content and beta function of the relevant $\mathrm{SU}(2)$ factor. In flavour models, these symmetry-breaking scales are typically well-separated, by roughly one order of magnitude, and this correction is virtually irrelevant. We can therefore safely integrate every instanton contribution of each gauge group in the SSB chain over the full range of $\rho$. The only exception arises for $\rm{Sp}(4)$ broken by a single $\mathbf{5}$. In this case, the scalar action vanishes for instantons embedded in either of the unbroken $\rm{SU}(2)$ factors, in which case  the integral over $\rho$ can be divergent.\footnote{
Note that the vacuum manifold $\rm{Sp}(4)/ \rm{SU}(2)\times \rm{SU}(2) \simeq S^4$ has vanishing $\pi_3$, which roughly means that we cannot embed an instanton configuration purely within the broken generator directions. 
}
Whether or not the integral is divergent depends also on the matter content of the theory, but we note that it is the case in the scenarios we consider in \cref{sec:unification}, for which we therefore need to impose the cut-off regulating the integral and use the formula in \cref{eq:sp4WCapprox}.

\section{Phenomenological details} \label{app:pheno}

The leading experimental constraints on the gauge bosons predicted by the TeV scale breaking step in the flavour deconstruction models of interest come from electroweak precision observables (EWPOs), which comprise measurements from the $Z$-pole and $W$-threshold, and high mass Drell--Yan searches with leptonic final states at the LHC. As mentioned in the main text, the constraints coming from flavour observables, in particular the $B_s \to \mu^+ \mu^-$ branching ratio for the case of deconstructed ${\rm SU}(2)_L$ and $B \to X_s \gamma$ constraints for the right-handed version, are subleading given present data for these models~\cite{Davighi:2023xqn,Davighi:2023evx,Davighi:2025cqx,deBlas:2025gyz}.
Here we provide the necessary matching details used to produce the constraints from EWPOs and Drell--Yan data, which we show in Fig.~\ref{fig:pheno_lowscale} alongside the proton decay constraints that are the main subject of this work. 
To obtain them, we match the heavy gauge bosons to the relevant dimension-6 SMEFT operators at tree level. We describe the two low-scale models separately, starting with the slightly simpler case of deconstructed ${\rm SU}(2)_L$.

\subsection{Model with \texorpdfstring{$\mathrm{SU}(2)_L^{[3]}$}{SU(2)L[3]} breaking}

We consider the gauge bosons produced by the symmetry breaking step
\begin{equation}
    \langle \Sigma_L \rangle 
    \,\,: \,\,
    {\rm SU}(2)_L^{[12]} \times {\rm SU}(2)_L^{[3]} \longrightarrow {\rm SU}(2)_L
\end{equation}
where $\Sigma_L \sim (\bf{2,2})$ of ${\rm SU}(2)_L^{[12]} \times {\rm SU}(2)_L^{[3]}$ and gets a vev $\langle \Sigma_L \rangle = v_L \epsilon_{a_1 a_2}$~\cite{Davighi:2023xqn}.
This gives a triplet of heavy gauge bosons transforming in the adjoint representation of ${\rm SU}(2)_L$, all with the same mass
\begin{equation}
    M_L = v_L \sqrt{g_{L,12}^2 + g_{L,3}^2} = \frac{2 g_L v_L}{\sin 2\theta},
\end{equation}
where the gauge mixing angle parameter is given by $\tan\theta := g_{L,12}/g_{L,3}$, and $g_L$ is the SM value of the $SU(2)_L$ gauge coupling.

The relevant phenomenology is determined by these two parameters, $\theta$ and $M_L$. For EWPOs, the relevant Wilson coefficients are~\cite{Davighi:2023xqn}:
\begin{align}
    C_{Hl}^{(3)ii} &= C_{Hq}^{(3)ii} = \frac{g_L^2}{4M_L^2}, \qquad i = 1,2, \\
    C_{Hl}^{(3)33} &= C_{Hq}^{(3)33} = - \frac{g_L^2 \cot^2\theta}{4M_L^2},    \\
    C_{ll}^{1221} &= - \frac{g_L^2 \tan^2\theta}{4M_L^2},   
\end{align}
where the particular 4-lepton operator $O_{ll}^{1221}$ is relevant because it shifts the extraction of $G_F$ from muon decay, which results in a shift to the $W$-boson mass. With these matching formulae, we perform an EWPO fit to data, by adapting the likelihood given in Ref.~\cite{Breso-Pla:2021qoe} (in particular, to include the recent CMS measurement of the $W$-boson mass~\cite{CMS:2024lrd}, which we include via the combination given in Ref.~\cite{Reina:2025suh}).

For Drell--Yan, the relevant SMEFT operators are the semi-leptonic ones, which contribute to the parton-level cross-sections $q \bar{q} \to \ell \bar\ell$ or $\ell \bar{\nu}$ and thus to $pp \to \ell \bar\ell$ ($\ell \nu$). For this model, matching gives:
\begin{align}
    C_{lq}^{(3) iijj} &= - \frac{g_L^2 \tan^2\theta}{4M_L^2}, \\
    C_{lq}^{(3) ii33} &=  C_{lq}^{(3) 33ii} = \frac{g_L^2}{4M_L^2}, \\
    C_{lq}^{(3)3333} &= - \frac{g_L^2 \cot^2\theta}{4M_L^2},
\end{align}
where $i, j \in \{1,2\}$. These generate effects in both the charged and neutral current channels. We take both into account, using the \texttt{HighPT} tool~\cite{Allwicher:2022gkm,Allwicher:2022mcg} to compute the combined $\chi^2$ function given data in all six relevant channels ($ee, \mu\mu, \tau\tau, e\nu, \mu\nu, \tau\nu$), from which we obtain the 95\% CL constraints shown in the main text.

For completeness, we briefly comment on flavour. If we assume down-alignment (which we do in the main text to compute our proton-decay bounds), then $B_s \to \mu\mu$ receives a vanishing contribution at tree level. For up-alignment, by contrast, the contribution to the weak effective theory (WET) Wilson coefficient $\delta C_{10}^\mu$ is maximised within the model. Even with up-alignment, however, the constraint from the $B_s \to \mu\mu$ branching ratio measurement is subleading compared to the constraint from the EWPO fit (see the updated plots produced for the European Strategy for Particle Physics Update 2026~\cite{deBlas:2025gyz}), so we do not plot it here.

\subsection{Model with \texorpdfstring{$\mathrm{SU}(2)_R^{[3]}$}{SU(2)R[3]} breaking}

In order to understand the complementary constraints on a model with a deconstructed $SU(2)_R^{[3]}$ gauge factor, it is necessary to take some benchmark model. 
The leading effects are generated by the TeV scale symmetry breaking step, which links some light-generation-philic version of hypercharge with an ${\rm SU}(2)_R^{[3]}$ gauge factor.

To be concrete, we consider a hybrid of the scenarios in Refs.~\cite{Covone:2024elw} and~\cite{Davighi:2025cqx}, with a single TeV symmetry breaking step:
\begin{equation}
    \langle \Sigma_R \rangle 
    \,\,: \,\,
    {\rm U}(1)_X \times {\rm SU}(2)_R^{[3]} \longrightarrow {\rm U}(1)_Y, \qquad X = Y^{[12]} + \frac{1}{2}(B-L)^{[3]}\, ,
\end{equation}
where the link field transforms in the representation $\Sigma_R \sim (\frac{1}{2}, {\bf 2})$ of the gauge group before symmetry breaking.
The gauge couplings satisfy a matching condition:
\begin{equation}
    \frac{1}{g_X^2} + \frac{1}{g_{R,3}^2} = \frac{1}{g_Y^2}, 
\end{equation}
so we can parametrise the ratio of gauge couplings via a mixing angle, as we did for the $SU(2)_L$ case. Here, it is
\begin{equation}
    g_Y = g_X \cos\theta = g_{R,3} \sin\theta\, .
\end{equation}
Taking the vacuum expectation value to be $\langle \Sigma_R \rangle = (0, v_X /\sqrt{2})^T$, we get a multiplet of charged and neutral heavy gauge bosons, with masses
\begin{equation}
    M_{Z_R} = \frac{v_X}{2} \sqrt{g_X^2+g_{R,3}^2}, \qquad M_{W_R}=\frac{g_{R, 3} v_X}{2}
\end{equation}
There are only two independent parameters. We can take these to be the gauge mixing angle $\theta$ and $M_R:= M_{Z_R}$, with the $W_R$ mass then determined as $M_{W_R} = M_{R} \cos\theta$.

To compute the phenomenological constraints, the SMEFT matching is essentially identical to that performed in Ref.~\cite{Davighi:2025cqx}, which recall did not gauge a full ${\rm SU}(2)_{R}^{[3]}$ but only ${\rm U}(1)_R^{[3]}$, {\em except} for one key difference: in the present case, the RH charged $W_R^\pm$ bosons give an additional contribution to the SMEFT operator $C_{HD}$, which is now
\begin{equation}
    C_{HD} = \frac{g_Y^2}{2M_R^2}(1+ \sec^2\theta)
\end{equation}
and thence to the $W$ boson mass. We find (see Fig.~\ref{fig:pheno_lowscale}) that this serves to make the constraint from the EWPO fit a lot {\em stronger} than that obtained in~\cite{Davighi:2025cqx}. 
The remaining dimension-6 Wilson coefficients, which contribute to both EWPOs and the neutral current Drell--Yan cross-sections, are the same as in~\cite{Davighi:2025cqx}, so we do not reproduce them here.

There is another potentially important difference, with respect to the model in~\cite{Davighi:2025cqx}, due to the $W_R$ gauge boson. That is the tree-level exchange of $W_R$ which induces $b\to s\gamma$
at one loop. This constraint was estimated in~\cite{Covone:2024elw}, and it is straightforward to adapt to our conventions here. The relevant SMEFT operator is 
\begin{equation}
    C_{Hud}^{33} = \frac{g_Y^2}{M_R^2 \sin^2 2\theta}\, ,
\end{equation}
which gives rise to the flavour-changing $b \to s\gamma$ transitions via a top-$W$ loop, with $m_t/m_b$-enhancement. The resulting bound is
\begin{equation}
    \frac{M_R}{\rm{TeV}} \gtrsim \frac{1.15}{\sin2\theta}
\end{equation}
which is based on the results of Ref.~\cite{Allwicher:2023shc}. As in the treatment of Ref.~\cite{Covone:2024elw}, this result assumes negligible right-handed mixing. Note that it is independent of the down-/up-alignment assumption regarding the left-handed quarks, because the effect comes from the $W$ boson loop and so directly picks up the physical CKM angles. This bound is significantly weaker than that coming from the EWPOs throughout the parameter space plotted in Fig.~\ref{fig:pheno_lowscale}, and so we do not present it on the plot.

\bibliographystyle{JHEP}
\bibliography{refs}

\end{document}